\documentclass[journal,10pt,letterpaper]{IEEEtran}
\usepackage{amsmath,amssymb,amsthm}
\usepackage{booktabs,array}
\usepackage{xcolor}
\definecolor{dkgreen}{rgb}{0,0.42,0}
\definecolor{dkpurple}{rgb}{0.50,0,0.55}
\usepackage{graphicx}
\usepackage{tikz}
\usetikzlibrary{calc,arrows.meta}
\usepackage[colorlinks=true,linkcolor=blue,citecolor=blue,urlcolor=blue]{hyperref}

\newtheoremstyle{claim}{8pt}{8pt}{\itshape}{}{\bfseries}{.}{0.5em}{}
\theoremstyle{claim}
\newtheorem{theorem}{Theorem}
\newtheorem{proposition}{Proposition}
\newtheorem{assumption}{Assumption}
\newtheoremstyle{rem}{8pt}{8pt}{\upshape}{}{\bfseries}{.}{0.5em}{}
\theoremstyle{rem}
\newtheorem{remark}{Remark}
\allowdisplaybreaks
\title{Donut-Drift Stabilization: A Benchmark\\
in Nonlinear Control of High-Sideslip Driving}
\author{Miroslav~Krsti\'c,~\IEEEmembership{Fellow,~IEEE}%
\thanks{The author is with the Department of Mechanical and Aerospace Engineering, University of California San Diego, La Jolla, CA 92093-0411 USA (e-mail: mkrstic@ucsd.edu).}}
\date{}

\makeatletter\@beginparpenalty=0\makeatother
\begin{document}
\maketitle
\begin{abstract}
Drifting, in which the rear tires of a car slide and the car travels at a large sideslip angle, has been controlled in experiments by linear feedback, by nested loops and by predictive control, but no feedback design comes with a Lyapunov function that covers the position of the car together with its velocities. We give such a design for the donut, the steady drift around a circle, with the throttle and the steering as the only inputs. The drifting car has a structure that admits backstepping in polar coordinates about the center of the donut. The paper's basic idea is to introduce, as the system's output, the quantity that we call the donut center error: the vector from the donut's center to the center of the circle that has the donut's radius, passes through the midpoint of the car's rear axle, and has, at that midpoint, a tangent that makes an angle with the car's heading equal to the donut's sideslip angle. The throttle input has two competing effects on the car, as the drive force and through the lateral friction that it leaves to the sliding rear tires. We resolve this dual role by transforming the lateral velocity into stable zero dynamics. Our control law stabilizes the donut with a strict Lyapunov function of all five states. In simulations from a difficult start, in which the car drifts around the donut the wrong way, an LQR used for comparison fails, whereas backstepping with state-dependent gains and nonlinear MPC (NMPC) complete convergence to the donut motion in the same amount of time. However, in the computation time that the NMPC with a general-purpose solver spends to arrive at the donut, the backstepping control law completes the computation for $2200$ laps of the donut.
\end{abstract}

\section{Introduction}\label{sec:intro}

We stabilize a car in a drift around a circle, the donut, in all five of its states, with the throttle and the steering as the only inputs, and we prove the stability with a Lyapunov function. A drift is the motion that the stability control of a production car \cite{ulsoy12} is built to prevent. The rear tires slide sideways, the front wheels point against the turn, and the car travels at a sideslip angle of thirty or forty degrees. The throttle then does two things at once: it drives the car forward, and it sets how much lateral friction the sliding rear tires have left. Expert drivers hold this motion by feel. For feedback design it is a problem with five states and two coupled inputs, at an equilibrium outside the limits within which a car is normally controlled.

Our approach starts from the observation that the drifting car has more structure than it appears to have. In polar coordinates about the center of the donut, and after one transformation of the velocity errors and one of the position errors, its model consists of two parallel chains in strict-feedback form. Backstepping applies to these chains. It gives the throttle and the steering as closed-form functions of the measured states, and a Lyapunov function that contains all five states.

This paper is an outgrowth of our work on the stabilization of vehicles in polar coordinates, which began with the parking of the unicycle \cite{uni2,uni}. The step on which the paper builds most directly is our stabilization of the kinematic bicycle model of a car \cite{bike}. There a change of coordinates, built on the polar coordinates of the rear axle, brings the model of the car into strict-feedback form, and backstepping parks the car by feedback. We take this approach from the car that grips, at parking speeds, to the car that slides: the drifting car is the car of \cite{bike} with rear tires that slide, and the kinematic bicycle is its limit of full grip. For the sliding we draw on our control of underactuated surface vessels, which have a sway speed, a state on which no input acts. The direct precursor is the underway docking of \cite{ship2}, in which a vessel is brought to another vessel that keeps a strictly positive speed. Like the car on the donut, that vessel is held in motion and is not parked, and the methodology of \cite{ship2} carries over from ship sway to driving with drift, with the damping of the water replaced by a tire friction that the throttle sets. Unlike \cite{uni2,ship2,uni,bike}, the result in this paper is not global since the drifting car has a bounded tire-force budget shared between propulsion and lateral correction.

\subsection{Literature}\label{sec:lit}

\paragraph{From suppression of sideslip to drift equilibria}
Before drifting, the control of a car at the limit of tire grip was studied as path following on slippery roads, where sideslip is to be suppressed. Falcone et al.\ \cite{falcone07} steer the front wheels by MPC to follow a path on ice, in experiments on a passenger car, and Palmieri et al.\ \cite{palmieri12} keep the yaw rate and the lateral velocity within a robust invariant set so that the tires do not saturate. For the car that grips, with the tires modeled by hyperbolic PDEs, Romano et al.\ justify static tire models by singular perturbation \cite{romano-sp}, stabilize an oversteering car above its critical speed by backstepping with a Lyapunov functional of the vehicle and tire states \cite{romano-pass}, and estimate the friction coefficients by an adaptive observer \cite{romano-obs}. Velenis and Tsiotras \cite{velenis05} and Velenis, Tsiotras and Lu \cite{velenis08} analyzed the high-sideslip cornering of rally drivers by numerical optimization, in which trail braking emerges as a minimum-time maneuver, computed in open loop. Voser, Hindiyeh and Gerdes \cite{vhg} then treated large sideslip as a condition to be held. They found the drift equilibria of a car with sliding rear tires and showed that these equilibria are unstable when the steering angle and the speed are fixed. Velenis, Frazzoli and Tsiotras \cite{velenis09,velenis10} derived the drift equilibria under combined tire forces and stabilized them by sliding-mode control of the wheel torques.

\paragraph{Linear feedback about a drift equilibrium}
Velenis et al.\ \cite{velenis} stabilize the speed, the sideslip angle and the yaw rate of a rear-wheel-drive car by LQR, followed by a backstepping step for the wheel speed, without the position of the car in the model. Park and Kang \cite{park} track a circular trajectory in a drift by LQR on a scale car. Peterson, Goel and Gerdes \cite{peterson23} apply an LQR to the lateral velocity, the yaw rate and two path errors, with the longitudinal velocity held by the front brakes, and follow drift paths within centimeters on a full-scale car. Zhang, Tak\'acs and Orosz \cite{zhang25} stabilize steady turns, countersteered and not, by LQR in simulation.

\paragraph{Nonlinear feedback with nested loops}
Hindiyeh and Gerdes \cite{hindiyeh14} designed a nonlinear feedback for a drift and validated it on a test car. The yaw rate is their synthetic input to the sideslip dynamics, the tire forces are chosen so that the yaw-rate error decays, and the sliding rear tire is on the friction circle. The controlled states are the sideslip angle, the yaw rate and the longitudinal velocity, and the stability analysis in \cite{hindiyeh13} is local, with a quadratic Lyapunov function of the linearization validated numerically. The thesis \cite{hindiyeh13} also names the obstacle to an analytical guarantee: the rear drive force has to serve the lateral and the longitudinal objectives at once. Goh and Gerdes \cite{goh} added a circular path to this design, and Goh, Goel and Gerdes \cite{goh20} a general path. They invert the model with the friction circle numerically for the steering and the drive, and follow a path at $40^\circ$ of sideslip on a full-scale car. The speed is left uncontrolled, the wheel speed is commanded through a first-order filter, and no Lyapunov function is given for the closed loop. Joa et al.\ \cite{joa20} and Jia, Jing and Liu \cite{jia24} give local Lyapunov arguments for velocity states. Yang et al.\ \cite{yang22} propose the circular drift as a benchmark and analyze its kinematics about the center of the circle, with the car under PID loops.

\paragraph{Planned trajectories and predictive control}
A drift through a corner is a transient maneuver, and the designs for it combine a planned trajectory with tracking. Zhang et al.\ \cite{zhang17,zhang18} track a rule-based drift trajectory by an LQR mixed with open-loop inputs, and Gonzales et al.\ \cite{gonzales16,gonzales18} drift a scale car by state feedback with onboard estimation. You and Tsiotras \cite{you21} track the entry of a rally corner by a flatness-based controller and hold the slide by LQR about a drift equilibrium, on a fifth-scale car. Liniger, Domahidi and Morari \cite{liniger15} race scale cars by nonlinear MPC in real time, at $50$~Hz on an embedded processor, by solving at each step one convex quadratic program, obtained by linearization about the previous solution, with a solver generated for the structure of the problem. Nonlinear model predictive control has been applied to drifting, with the limits of the actuators included in the optimization \cite{goel22,goh24,meijer24}.

\paragraph{Reinforcement learning}
Cutler and How \cite{cutler16} trained, by reinforcement learning, a policy that brings a scale car from rest into a steady drift by steering alone, a task for which no driver in their laboratory had the skill.

\subsection{Contributions}

In the literature of Section \ref{sec:lit}, the feedback designs that come with a stability analysis cover the velocity states of the car, and the analysis is local and validated numerically, or it assumes that an inner loop tracks its command. The designs that include the position of the car are supported by experiments, simulations, or an analysis of the kinematics alone. A control law for the drifting car with a Lyapunov function for all of its states, the position included, is not available. The contributions of the paper are the following.

\begin{itemize}
\item We introduce the donut center error as the output of the drifting car: the vector from the donut's center to the center of the circle that has the donut's radius, passes through the midpoint of the car's rear axle, and has, at that midpoint, a tangent that makes an angle with the car's heading equal to the donut's sideslip angle. With this output, we bring the model of the drifting car into a vector strict-feedback form and obtain, by vector backstepping, a strict Lyapunov function of all five states, where the nested-loop designs \cite{hindiyeh14,goh20} leave the stability of the full state to numerical validation.
\item We stabilize the donut with the throttle and the steering alone, in spite of the dual role that the sliding of the rear tires gives to the throttle, which \cite{hindiyeh13} resolves with the differential torque at the rear wheels and \cite{peterson23} with the front brakes. We do so by introducing a transformation of the lateral velocity into exponentially stable zero dynamics, on which the throttle and the steering do not act to first order.
\item The donut is posed as a benchmark in polar coordinates about its center. The equilibria, the linearization, its eigenvalues and its controllability are obtained in closed form, which gives an LQR for comparison. In simulations with the complete rear tire model, from a start in which the car drifts around the donut the wrong way, the LQR fails, and the backstepping control law returns the car to the donut as soon as a nonlinear MPC does, with $1300$ times less computation per step.
\end{itemize}

\subsection*{Notation}

Angles and the yaw rate are positive counterclockwise. Lateral velocities and lateral forces are positive to the left of the heading.

{\small
\noindent\begin{tabular}{@{}>{$}p{0.24\columnwidth}<{$}p{0.71\columnwidth}@{}}
\toprule
\multicolumn{2}{@{}l}{\emph{Geometry (Fig.~\ref{fig:car})}}\\
\midrule
P,\ G & Midpoint of the rear axle; center of mass.\\
O_d & Center of the donut.\\
\rho & Distance from $P$ to $O_d$.\\
\gamma & Angle from the heading to the line from $P$ to $O_d$.\\
\delta & Angle from a fixed reference direction to the line from $P$ to $O_d$.\\
\ell_f,\ \ell_r,\ L & Distances from $G$ to the front and rear axles; wheelbase $L=\ell_f+\ell_r$.\\
\end{tabular}\par\nointerlineskip
\noindent\begin{tabular}{@{}>{$}p{0.24\columnwidth}<{$}p{0.71\columnwidth}@{}}
\midrule
\multicolumn{2}{@{}l}{\emph{Velocities}}\\
\midrule
u_b,\ v_b & Longitudinal and lateral velocity of $P$.\\
r_b & Yaw rate.\\
\end{tabular}\par\nointerlineskip
\noindent\begin{tabular}{@{}>{$}p{0.24\columnwidth}<{$}p{0.71\columnwidth}@{}}
\midrule
\multicolumn{2}{@{}l}{\emph{Forces, tires, inputs}}\\
\midrule
\varphi & Steering angle of the front wheels (input).\\
F_x & Drive force of the rear wheels (input).\\
F_f,\ F_r & Lateral forces of the front and rear tires.\\
\alpha_f,\ \alpha_r & Slip angles of the front and rear tires.\\
C_f,\ C_r & Cornering stiffnesses of the front and rear tires.\\
N_f,\ N_r & Normal loads on the front and rear axles.\\
m,\ I_z,\ \mu,\ g & Mass; yaw moment of inertia; friction coefficient; gravity.\\
\tau_u,\ \tau_r & Longitudinal force per unit mass; yaw moment of the front tire force per unit inertia (inputs of the drift model).\\
\sigma(\tau_u) & Lateral friction of the sliding rear tires, per unit mass.\\
\tau_{\max} & Largest longitudinal force per unit mass, $\tau_{\max}=\mu g\,\ell_f/L$.\\
\end{tabular}\par\nointerlineskip
\noindent\begin{tabular}{@{}>{$}p{0.24\columnwidth}<{$}p{0.71\columnwidth}@{}}
\midrule
\multicolumn{2}{@{}l}{\emph{Donut}}\\
\midrule
R,\ \beta & Radius; sideslip angle (angle from the velocity of $P$ to the heading).\\
V,\ \omega & Speed of $P$ on the donut, $V=\sqrt{\mu g R}$; yaw rate on the donut, $\omega=V/R$.\\
\kappa^* & Tangent of the steering angle on the donut.\\
\tilde\rho,\tilde\gamma,\tilde v,\tilde u,\tilde r & Errors of the five states relative to the donut.\\
\tilde\tau_u,\ \tilde\tau_r & Errors of the two inputs relative to the donut.\\
\bottomrule
\end{tabular}\par}

\section{Full model in polar coordinates}\label{sec:full}

\begin{figure}[t]
\centering
\begin{tikzpicture}[scale=0.7,>=Stealth,line cap=round,line join=round]
\def\R{8.6}\def\thP{-62}\def\bet{42}\def\lr{2.25}\def\lf{1.95}
\pgfmathsetmacro\tang{\thP+90}
\pgfmathsetmacro\h{\tang+\bet}
\pgfmathsetmacro\Lc{\lr+\lf}
\pgfmathsetmacro\phis{atan((\Lc/\R-sin(\bet))/cos(\bet))}
\pgfmathsetmacro\los{\thP+180}
\coordinate (O) at (0,0);
\coordinate (P) at (\thP:\R);
\coordinate (G) at ($(P)+(\h:\lr)$);
\coordinate (F) at ($(P)+(\h:\Lc)$);
\draw[densely dashed,gray] (O) ++(-100:\R) arc (-100:-18:\R);
\node[gray,font=\small] at (-92:\R+0.38) {circle $\rho=R$};
\begin{scope}[shift={(P)},rotate=\h]
 \draw[fill=black!5,rounded corners=4pt] (-0.9,-0.85) rectangle (\Lc+0.95,0.85);
 \draw[fill=black!70] (-0.48,-0.15) rectangle (0.48,0.15);
\end{scope}
\begin{scope}[shift={(F)},rotate=\h+\phis]
 \draw[fill=black!70] (-0.48,-0.15) rectangle (0.48,0.15);
\end{scope}
\draw[densely dashed] (P) -- ($(P)+(\h:\Lc+2.9)$) node[above,font=\small] {heading};
\draw[densely dashed,gray] (P) -- ($(P)+(0:4.3)$) node[right,font=\small,black,align=left] {reference\\direction};
\draw[densely dashed] (F) -- ($(F)+(\h+\phis:2.9)$);
\draw[line width=0.9pt] (P) -- (O) node[pos=0.5,above right=-1pt] {$\rho$};
\draw[->,line width=0.9pt] (P) -- ($(P)+(\tang:4.0)$) node[right,font=\small] {velocity of $P$};
\draw[->] ($(P)+(0:0.8)$) arc (0:\los:0.8);
\node at ($(P)+(\los+22:1.08)$) {$\delta$};
\draw[->] ($(P)+(\h:1.35)$) arc (\h:\los:1.35);
\node at ($(P)+(0.5*\h+0.5*\los:1.65)$) {$\gamma$};
\draw[<-] ($(P)+(\h:1.35)$) arc (\h:\tang:1.35);
\node at ($(P)+(0.5*\h+0.5*\tang:1.68)$) {$\beta$};
\draw[->] ($(F)+(\h:2.2)$) arc (\h:\h+\phis:2.2);
\node at ($(F)+(\h+0.5*\phis:2.5)$) {$\varphi$};
\draw[->,line width=1.6pt,blue!70!black] ($(P)+(\h+180:2.75)$) -- ($(P)+(\h+180:1.0)$) node[pos=0.45,right=2pt] {$F_x$};
\draw[->,line width=1.6pt,blue!70!black] (P) -- ++(\h+90:1.9) node[left] {$F_r$};
\draw[->,line width=1.6pt,blue!70!black] (F) -- ++(\h+\phis+90:1.9) node[left] {$F_f$};
\draw[->] ($(G)+(\h+60:0.5)$) arc (\h+60:\h+300:0.5);
\node[font=\small] at ($(G)+(\h+90:0.0)+(\h:0.78)+(\h+90:0.3)$) {$r_b$};
\begin{scope}[shift={(P)},rotate=\h]
 \draw[gray,thin] (0,-0.85) -- (0,-1.5) (\lr,-0.85) -- (\lr,-1.5) (\Lc,-0.85) -- (\Lc,-1.5);
 \draw[<->] (0,-1.35) -- (\lr,-1.35) node[midway,below right=-1pt] {$\ell_r$};
 \draw[<->] (\lr,-1.35) -- (\Lc,-1.35) node[midway,below right=-1pt] {$\ell_f$};
\end{scope}
\fill (O) circle (1.8pt) node[above left] {$O_d$};
\fill (P) circle (1.8pt);
\node at ($(P)+(\h+180:0.45)+(\h-90:0.42)$) {$P$};
\fill (G) circle (1.5pt);
\node[font=\small] at ($(G)+(\h-90:0.32)$) {$G$};
\end{tikzpicture}
\caption{Car in a counterclockwise drift about $O_d$. The polar variables $\rho$, $\gamma$, $\delta$ are those of the rear-axle midpoint $P$. The velocities $u_b$ and $v_b$ are the components of the velocity of $P$ along the heading and to the left of the heading; in the drift shown, $v_b<0$. The forces $F_x$, $F_r$, $F_f$ are drawn in their positive directions. The steering angle $\varphi$ shown is negative: the front wheels are turned against the turn.}
\label{fig:car}
\end{figure}
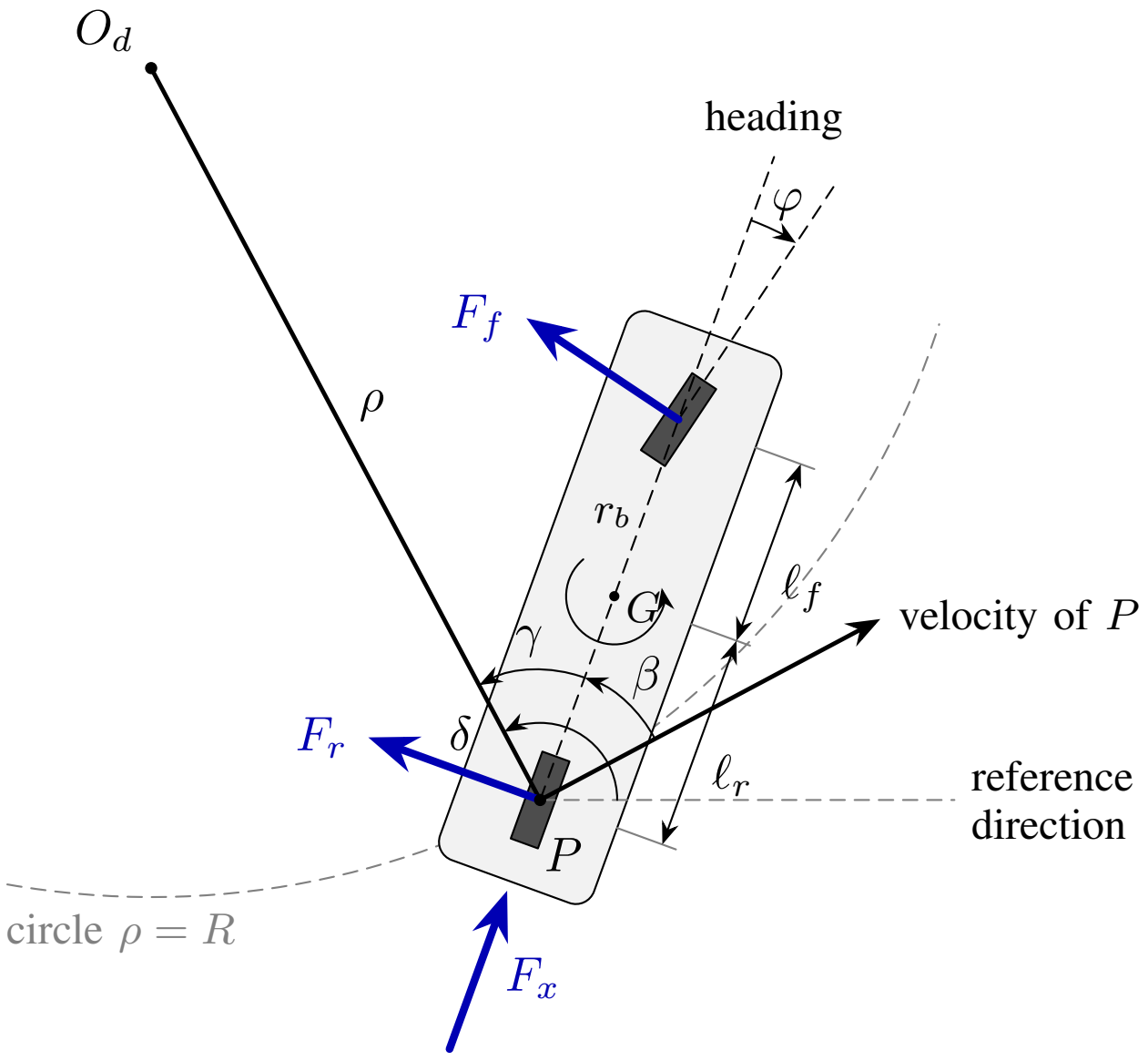

{The model is the single-track model with Fiala tires of Voser, Hindiyeh and Gerdes \cite{vhg}, who treat the longitudinal velocity as a parameter and the steering angle as the only input. Here the model also has the surge equation, the drive force $F_x$ as a second input, and the limit that $F_x$ places on the lateral force of the rear tires. It is written for the rear-axle midpoint $P$ and in the polar variables of Fig.~\ref{fig:car}.} The lateral velocity of the center of mass is $v_b+\ell_r r_b$. The motion of $P$ relative to $O_d$ is
\begin{subequations}\label{eq:kin}
\begin{align}
\dot\rho &= -u_b\cos\gamma - v_b\sin\gamma, \label{eq:rho}\\
\dot\delta &= \frac{u_b\sin\gamma - v_b\cos\gamma}{\rho}, \label{eq:delta}\\
\dot\gamma &= \frac{u_b\sin\gamma - v_b\cos\gamma}{\rho} - r_b, \label{eq:gamma}
\end{align}
\end{subequations}
and the balance of forces and of the yaw moment gives
\begin{subequations}\label{eq:dyn}
\begin{align}
\dot v_b &= -u_b r_b + \Big(\frac1m-\frac{\ell_f\ell_r}{I_z}\Big)F_f\cos\varphi + \Big(\frac1m+\frac{\ell_r^2}{I_z}\Big)F_r, \label{eq:v-full}\\
\dot u_b &= (v_b+\ell_r r_b)\,r_b + \frac1m\big(F_x - F_f\sin\varphi\big), \label{eq:u-full}\\
\dot r_b &= \frac{1}{I_z}\big(\ell_f F_f\cos\varphi - \ell_r F_r\big). \label{eq:r-full}
\end{align}
\end{subequations}

The tire forces are functions of the slip angles
\begin{equation}\label{eq:slip}
\alpha_f=\arctan\frac{v_b+L\,r_b}{u_b}-\varphi,\qquad
\alpha_r=\arctan\frac{v_b}{u_b},
\end{equation}
which are the angles from the direction in which each wheel points to the direction in which its axle moves. With the Fiala tire function
\begin{equation}\label{eq:fiala}
\begin{aligned}
&\Phi(\alpha;C,\bar F)=\\
&\quad\begin{cases}
-C\tan\alpha+\dfrac{C^2}{3\bar F}\,|\tan\alpha|\tan\alpha & \\[6pt]
\quad-\dfrac{C^3}{27\bar F^2}\tan^3\alpha, & |\tan\alpha|<\dfrac{3\bar F}{C},\\[10pt]
-\bar F\,\operatorname{sgn}\alpha, & |\tan\alpha|\ge\dfrac{3\bar F}{C},
\end{cases}
\end{aligned}
\end{equation}
in which $C$ is the cornering stiffness and $\bar F$ the largest lateral force, the two tire forces are
\begin{equation}\label{eq:tires}
\begin{aligned}
F_f&=\Phi\big(\alpha_f;\,C_f,\,\mu N_f\big),\\
F_r&=\Phi\Big(\alpha_r;\,C_r,\,\sqrt{(\mu N_r)^2-F_x^2}\Big),
\end{aligned}
\end{equation}
with the normal loads
\begin{equation}\label{eq:loads}
N_f=mg\,\frac{\ell_r}{L},\qquad N_r=mg\,\frac{\ell_f}{L}.
\end{equation}
The drive force $F_x$ acts at the rear tires, and the friction limit $\mu N_r$ of those tires is shared between $F_x$ and $F_r$. This is why $F_x$ appears in the largest lateral force of the rear tires in \eqref{eq:tires}.

The model \eqref{eq:kin}--\eqref{eq:loads} has the six states $(\rho,\delta,\gamma,v_b,u_b,r_b)$ and the two inputs $(\varphi,F_x)$, with $u_b>0$ and $|F_x|<\mu N_r$.

\section{Model in drift condition}

Three steps bring \eqref{eq:dyn} to a form in which each input has one clear role.

\paragraph{Step 1: sway equation without the front tire force}

\begin{assumption}\label{as:Iz}
The yaw moment of inertia is $I_z=m\,\ell_f\ell_r$.
\end{assumption}

Under Assumption \ref{as:Iz} the coefficient of $F_f$ in \eqref{eq:v-full} is zero, and the coefficient of $F_r$ is $L/(m\ell_f)$. The rear-axle midpoint $P$ is then the point of the car that the front tire force does not accelerate sideways. For another value of $I_z$ the point with this property lies on the centerline at the distance $I_z/(m\ell_f)$ behind $G$.

\paragraph{Step 2: sliding rear tires}
The car is in the \emph{drift condition} when the rear tires slide, which by \eqref{eq:slip}--\eqref{eq:tires} is
\begin{equation}\label{eq:drift}
|v_b|\;\ge\;\frac{3\sqrt{(\mu N_r)^2-F_x^2}}{C_r}\;u_b .
\end{equation}
In a counterclockwise drift the rear axle slides to the right, $v_b<0$, and \eqref{eq:tires} gives
\begin{equation}\label{eq:Fr-drift}
F_r=\sqrt{(\mu N_r)^2-F_x^2}.
\end{equation}
The rear tire force in the drift condition does not depend on how fast the rear axle slides. It depends only on the drive force. This friction circle is derived from first principles by Velenis, Tsiotras, Canudas de Wit and Sorine \cite{velenis05vsd}, who obtain the force of a tire sliding in two directions from the principle of maximal dissipation rate, as the steady state of a dynamic friction model.

\paragraph{Step 3: yaw moment of the front tire force as input}
The inputs of the drift model are
\begin{equation}\label{eq:inputs}
\tau_u=\frac{F_x}{m},\qquad \tau_r=\frac{F_f\cos\varphi}{m\,\ell_r},
\end{equation}
the longitudinal force per unit mass and, by Assumption \ref{as:Iz}, the yaw moment of the front tire force per unit inertia. The term $F_f\sin\varphi/m$ in \eqref{eq:u-full} equals $\ell_r\,\tau_r\tan\varphi$.

\begin{assumption}\label{as:front}
The front tires grip and are stiff: the front wheels point in the direction in which the front axle moves,
\begin{equation}\label{eq:tanphi}
\tan\varphi=\frac{v_b+L\,r_b}{u_b}.
\end{equation}
\end{assumption}

Assumption \ref{as:front} is the limit of a large front cornering stiffness $C_f$: the slip angle $\alpha_f$ in \eqref{eq:slip} that produces the force $F_f$ of \eqref{eq:inputs} tends to zero, and $F_f$ remains an input within the friction limit $|F_f|\le\mu N_f$.

\paragraph{Drift model}
With Steps 1--3, and with $v_b<0$, the model \eqref{eq:kin}--\eqref{eq:dyn} becomes
\begin{subequations}\label{eq:drift-model}
\begin{align}
\dot\rho &= -u_b\cos\gamma - v_b\sin\gamma, \label{eq:d-rho}\\
\dot\gamma &= \frac{u_b\sin\gamma - v_b\cos\gamma}{\rho} - r_b, \label{eq:d-gamma}\\
\dot v_b &= -u_b r_b + \sigma(\tau_u), \label{eq:d-v}\\
\dot u_b &= v_b r_b + \ell_r r_b^2 + \tau_u - \ell_r\,\tau_r\,\frac{v_b+L\,r_b}{u_b}, \label{eq:d-u}\\
\dot r_b &= -\frac{1}{L}\,\sigma(\tau_u) + \tau_r, \label{eq:d-r}
\end{align}
\end{subequations}
where
\begin{equation}\label{eq:sigma}
\sigma(\tau_u)=\mu g\sqrt{1-\Big(\frac{\tau_u}{\tau_{\max}}\Big)^{2}},\qquad \tau_{\max}=\mu g\,\frac{\ell_f}{L},
\end{equation}
together with \eqref{eq:delta} for $\delta$. The angle $\delta$ does not appear on the right side of \eqref{eq:drift-model}. The drift model has the five states $(\rho,\gamma,v_b,u_b,r_b)$ and the two inputs $(\tau_u,\tau_r)$.

\begin{figure}[t]
\centering
\begin{tikzpicture}[
  box/.style={draw,rounded corners=3pt,line width=0.6pt,minimum width=11mm,minimum height=7mm,align=center,font=\small},
  sig/.style={font=\small},
  arr/.style={->,line width=0.8pt,>=stealth},
  ln/.style={line width=0.8pt}]
\def\xa{0.7} \def\xb{2.1} \def\xc{3.35} \def\xd{4.6} \def\xf{6.6} \def\xo{8.5}
\def\yt{1.9} \def\ym{0.95} \def\yb{0.0}
\useasboundingbox (-0.05,-0.95) rectangle (8.6,\yt+0.45);
\node[box] (bu) at (\xb,\yt) {\eqref{eq:d-u}};
\node[box] (bp) at (\xd,\yt) {\eqref{eq:d-rho}};
\node[box,line width=1.0pt] (bv) at (\xf,\ym) {\eqref{eq:d-v}};
\node[box] (br) at (\xb,\yb) {\eqref{eq:d-r}};
\node[box] (bg) at (\xd,\yb) {\eqref{eq:d-gamma}};
\draw[ln] (0,\yt) node[sig,above right] {$\tau_u$} -- (\xa,\yt);
\fill (\xa,\yt) circle (1.4pt);
\draw[arr] (\xa,\yt) -- (bu.west);
\draw[arr] (bu.east) -- node[sig,above,pos=0.3] {$u_b$} (bp.west);
\fill (\xc,\yt) circle (1.4pt);
\draw[arr] (\xc,\yt) |- ($(bv.west)+(0,0.2)$);
\draw[arr,line width=1.8pt] (\xa,\yt) |- (bv.west);
\draw[ln] (0,\yb) node[sig,above right] {$\tau_r$} -- (\xa,\yb);
\draw[arr] (\xa,\yb) -- (br.west);
\draw[arr] (br.east) -- node[sig,above,pos=0.3] {$r_b$} (bg.west);
\fill (\xc,\yb) circle (1.4pt);
\draw[arr] (\xc,\yb) |- ($(bv.west)+(0,-0.2)$);
\draw[arr] (bp.east) -- node[sig,above,pos=0.8] {$\rho$} (\xo,\yt);
\draw[arr] (bv.east) -- node[sig,above,pos=0.62] {$v_b$ (drift)} (\xo,\ym);
\draw[arr] (bg.east) -- node[sig,above,pos=0.8] {$\gamma$} (\xo,\yb);
\node[sig] at (4.25,-0.7) {(a) drift model \eqref{eq:drift-model}};
\end{tikzpicture}

\vspace{8pt}
\begin{tikzpicture}[
  box/.style={draw,rounded corners=3pt,line width=0.6pt,minimum width=11mm,minimum height=7mm,align=center,font=\small},
  sig/.style={font=\small},
  arr/.style={->,line width=0.8pt,>=stealth},
  darr/.style={->,line width=1.1pt,>=stealth,line cap=round,dash pattern=on 0pt off 3.2pt,draw=black!40},
  ln/.style={line width=0.8pt}]
\def\xa{0.7} \def\xb{2.1} \def\xc{3.35} \def\xd{4.6} \def\xe{5.5} \def\xf{6.6} \def\xo{8.5}
\def\yt{2.3} \def\ym{1.15} \def\yb{0.0}
\useasboundingbox (-0.05,-0.95) rectangle (8.6,\yt+0.45);
\node[box] (bn) at (\xb,\yt) {\eqref{eq:epsd-en}};
\node[box] (br) at (\xd,\yt) {\eqref{eq:epsd-rho}};
\node[box] (bw) at (\xb,\yb) {\eqref{eq:epsd-w}};
\node[box] (bg) at (\xd,\yb) {\eqref{eq:epsd-gamma}};
\node[box,line width=1.0pt,minimum height=13mm] (bz) at (\xf,\ym) {\eqref{eq:epsd-z}};
\draw[ln] (0,\yt) node[sig,above right] {$\tau_u$} -- (\xa,\yt);
\draw[arr] (\xa,\yt) -- (bn.west);
\draw[arr] (bn.east) -- node[sig,above,pos=0.3] {$e_n$} (br.west);
\fill (\xc,\yt) circle (1.4pt);
\draw[arr] (br.east) -- node[sig,above,pos=0.8] {$\varepsilon_\rho$} (\xo,\yt);
\fill (\xe,\yt) circle (1.4pt);
\draw[ln] (0,\yb) node[sig,above right] {$\tau_r$} -- (\xa,\yb);
\draw[arr] (\xa,\yb) -- (bw.west);
\draw[arr] (bw.east) -- node[sig,above,pos=0.3] {$\varpi$} (bg.west);
\fill (\xc,\yb) circle (1.4pt);
\draw[arr] (bg.east) -- node[sig,above,pos=0.8] {$\varepsilon_\gamma$} (\xo,\yb);
\fill (\xe,\yb) circle (1.4pt);
\draw[arr]  (\xe,\yt) |- ($(bz.west)+(0,0.48)$);
\draw[arr]  (\xc,\yt) |- ($(bz.west)+(0,0.30)$);
\draw[darr] (\xa,\yt) |- ($(bz.west)+(0,0.12)$);
\draw[darr] (\xa,\yb) |- ($(bz.west)+(0,-0.12)$);
\draw[arr]  (\xc,\yb) |- ($(bz.west)+(0,-0.30)$);
\draw[arr]  (\xe,\yb) |- ($(bz.west)+(0,-0.48)$);
\fill (\xa,\yt) circle (1.4pt);
\fill (\xa,\yb) circle (1.4pt);
\draw[arr] (bz.east) -- node[sig,above,pos=0.5] {$\zeta$ (drift)} (\xo,\ym);
\node[sig] at (4.25,-0.7) {(b) model \eqref{eq:eps-dyn} for backstepping};
\end{tikzpicture}
\caption{Paths of the throttle $\tau_u$ and the steering $\tau_r$. Each box is the equation whose number it carries, with its state as the output. (a) In the drift model \eqref{eq:drift-model} the throttle drives the longitudinal velocity $u_b$, the steering drives the yaw rate $r_b$, and the sway speed $v_b$ of the drift is driven by $u_b$, by $r_b$, and by the throttle directly (thick arrow), through the friction $\sigma(\tau_u)$ of the sliding rear tires. (b) In the states $(\varepsilon_\rho,\varepsilon_\gamma,e_n,\varpi,\zeta)$ of \eqref{eq:eps}, \eqref{eq:T}, \eqref{eq:T-z} the model is \eqref{eq:eps-dyn}. The throttle drives $e_n$, the virtual input of $\varepsilon_\rho$, the steering drives $\varpi$, the virtual input of $\varepsilon_\gamma$, and the drift state $\zeta$ takes the place of $v_b$. The two inputs enter \eqref{eq:epsd-z} only through $\Delta_\zeta$ of \eqref{eq:Delta}, at second order (dotted arrows): in these states the throttle does not act on the drift to first order.}
\label{fig:paths}
\end{figure}
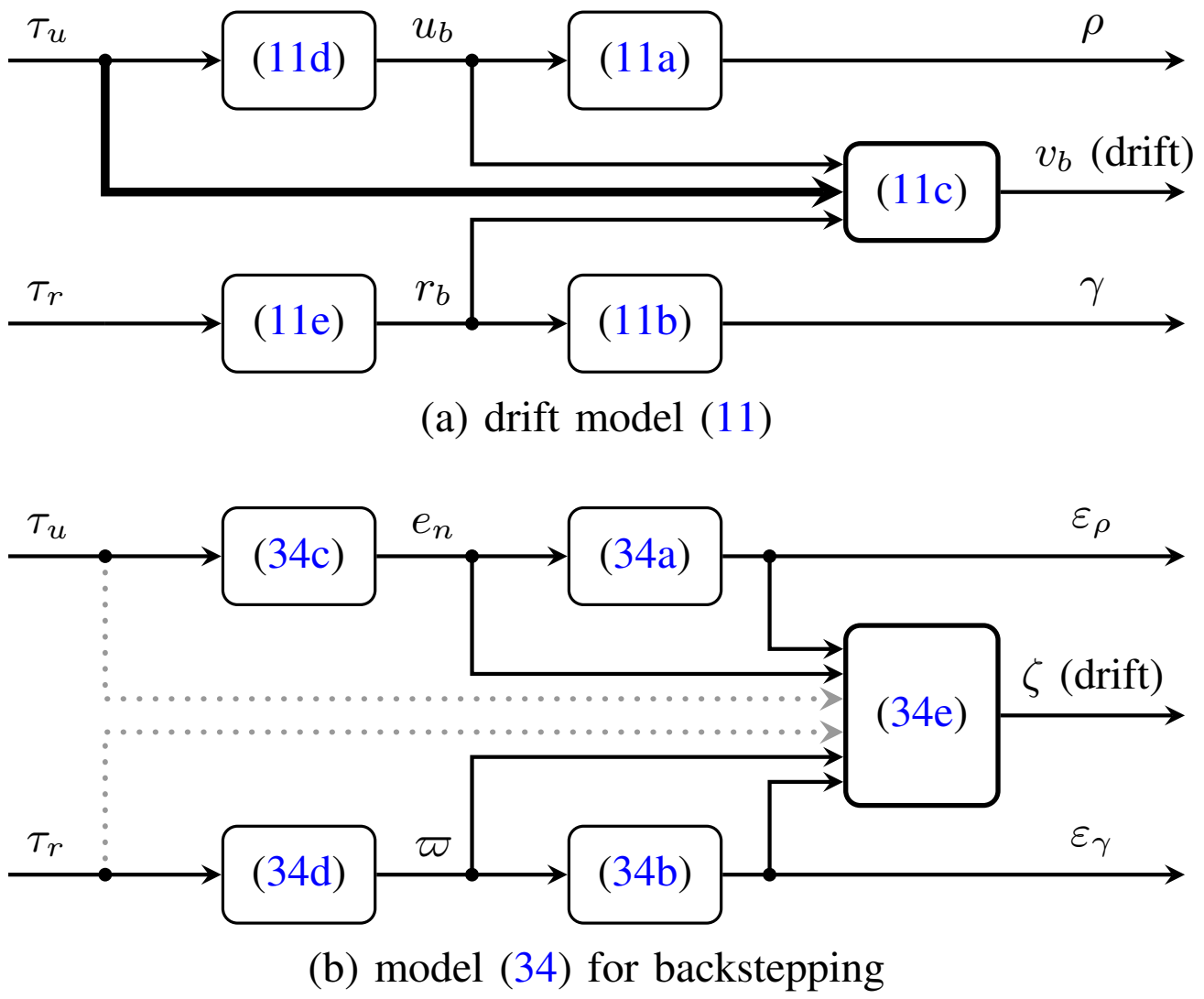

The roles of the terms in \eqref{eq:drift-model} are as follows. In the sway equation \eqref{eq:d-v}, the term $-u_b r_b$ is the outward lateral acceleration of the rear axle of a turning car, and $\sigma(\tau_u)$ is the friction of the sliding rear tires that opposes it. The friction $\sigma$ is the only sway damping in the model, it does not grow with the sliding speed, and its strength is set by the throttle: $\sigma=\mu g$ with no throttle and $\sigma=0$ at $\tau_u=\tau_{\max}$. The steering enters the yaw equation \eqref{eq:d-r} as the yaw moment $\tau_r$ and does not enter the sway equation. The last term of \eqref{eq:d-u} is the component of the front tire force along the car. Fig.~\ref{fig:paths}(a) shows the paths of the two inputs through \eqref{eq:drift-model}, with the throttle acting on the sway speed $v_b$ of the drift directly, through $\sigma(\tau_u)$ in \eqref{eq:d-v}. Section~\ref{sec:bs-transf} replaces the five states by $(\varepsilon_\rho,\varepsilon_\gamma,e_n,\varpi,\zeta)$, in which the model has the structure of Fig.~\ref{fig:paths}(b): the two inputs drive two chains, and they act on the drift state $\zeta$ only at second order.

The physical inputs are $F_x=m\,\tau_u$ and the steering angle, which in the limit of Assumption \ref{as:front} is given by \eqref{eq:tanphi}.

\begin{figure*}[t]
\centering
\begin{tikzpicture}[
  box/.style={draw,rounded corners=3pt,line width=0.6pt,inner xsep=9pt,inner ysep=7pt,align=center},
  lab/.style={font=\small,align=center},
  arr/.style={->,line width=0.8pt,>=stealth}]
\def\P#1{\textcolor{dkpurple}{#1}}
\def\G#1{\textcolor{dkgreen}{#1}}
\node[box] (b0) at (0,0) {$\begin{array}{c}\tilde\rho\\[3pt] \tilde\gamma\\[3pt] \tilde u\\[3pt] \tilde r\\[3pt] \tilde v\end{array}$};
\node[box] (b1) at (3.7,0) {$\begin{array}{c}\P{\varepsilon_\rho}\\[3pt] \P{\varepsilon_\gamma}\\[3pt] \tilde u\\[3pt] \tilde r\\[3pt] \tilde v\end{array}$};
\node[box] (b2) at (7.4,0) {$\begin{array}{c}\varepsilon_\rho\\[3pt] \varepsilon_\gamma\\[3pt] \P{e_n}\\[3pt] \P{\varpi}\\[3pt] \tilde v\end{array}$};
\node[box] (b3) at (11.1,0) {$\begin{array}{c}\varepsilon_\rho\\[3pt] \varepsilon_\gamma\\[3pt] e_n\\[3pt] \varpi\\[3pt] \G{\zeta}\end{array}$};
\node[box] (b4) at (14.8,0) {$\begin{array}{c}\varepsilon_\rho\\[3pt] \varepsilon_\gamma\\[3pt] \P{z_n}\\[3pt] \P{z_\varpi}\\[3pt] \zeta\end{array}$};
\draw[arr] (b0) -- node[above,font=\small] {\eqref{eq:eps}} (b1);
\draw[arr] (b1) -- node[above,font=\small] {\eqref{eq:T}} (b2);
\draw[arr] (b2) -- node[above,font=\small] {\eqref{eq:T-z}} (b3);
\draw[arr] (b3) -- node[above,font=\small] {\eqref{eq:zn}, \eqref{eq:zw}} (b4);
\node[lab,above=5pt] at (b0.north) {\strut errors of the\\ \strut error model \eqref{eq:err-model}};
\node[lab,above=5pt] at (b1.north) {\strut output\\ \strut};
\node[lab,above=5pt] at (b2.north) {\strut virtual\\ \strut inputs};
\node[lab,above=5pt] at (b3.north) {\strut zero\\ \strut dynamics};
\node[lab,above=5pt] at (b4.north) {\strut backstepping\\ \strut};
\end{tikzpicture}
\caption{The four changes of variables of the design. Each box holds the five states, and the states that an arrow changes are in color in the box at its head. The transformation \eqref{eq:eps} replaces the two position errors by the donut center error. The transformation \eqref{eq:T} replaces two velocity errors by the virtual inputs $e_n$, $\varpi$ of the donut center error. The transformation \eqref{eq:T-z} replaces the lateral velocity error $\tilde v$ by the zero dynamics state $\zeta$, on which the inputs do not act to first order. The backstepping transformation \eqref{eq:zn}, \eqref{eq:zw} replaces the two virtual inputs by the backstepping errors. The second, third and fourth boxes hold the states of the models \eqref{eq:out-model}, \eqref{eq:vi-model}, \eqref{eq:eps-dyn}, and the last box holds the states of the target system \eqref{eq:cl}.}
\label{fig:transforms}
\end{figure*}
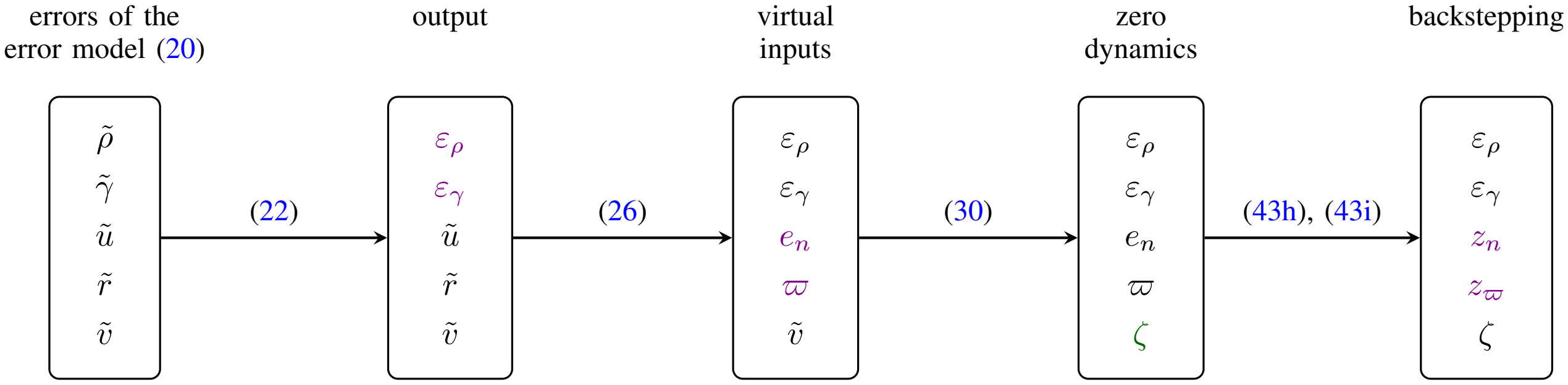

\section{Donut equilibria}\label{sec:eq}

A donut is a steady counterclockwise drift of $P$ on the circle of radius $R$ about $O_d$.

\begin{proposition}[Donut equilibria]\label{prop:donut}
For every radius $R>0$ and every sideslip angle $\beta\in(0,\pi/2)$, the drift model \eqref{eq:drift-model} has the equilibrium
\begin{equation}\label{eq:eq-state}
\begin{gathered}
\rho=R,\qquad \gamma=\frac{\pi}{2}-\beta,\\
v_b=-V\sin\beta,\qquad u_b=V\cos\beta,\qquad r_b=\omega,
\end{gathered}
\end{equation}
held by the inputs
\begin{equation}\label{eq:eq-input}
\tau_u=\tau_{\max}\sin\beta,\qquad \tau_r=\frac{\mu g}{L}\cos\beta,
\end{equation}
where
\begin{equation}\label{eq:Vomega}
V=\sqrt{\mu g R},\qquad \omega=\frac{V}{R}=\sqrt{\frac{\mu g}{R}} .
\end{equation}
Every equilibrium of \eqref{eq:drift-model} with $\rho=R$, $u_b>0$, $v_b<0$, $r_b>0$ is of this form. The equilibrium satisfies the drift condition \eqref{eq:drift} if and only if
\begin{equation}\label{eq:beta-drift}
\beta\ge\arctan\frac{3\mu N_r/C_r}{\sqrt{\dfrac12\Big(1+\sqrt{1+36\,\mu^2N_r^2/C_r^2}\,\Big)}}\,,
\end{equation}
and its front tire force satisfies $|F_f|\le\mu N_f$ if and only if
\begin{equation}\label{eq:beta-front}
\sin\beta\ge\frac{L}{2R}.
\end{equation}
\end{proposition}

The proof is in Appendix \ref{app:proof}.

The radius alone sets the speed and the yaw rate: the lateral acceleration $V\omega$ of the turn equals the friction limit $\mu g$. The sideslip angle $\beta$ is a free choice, and it sets the inputs. A larger sideslip takes more throttle and less yaw moment, and the pair \eqref{eq:eq-input} satisfies $(\tau_u/\tau_{\max})^2+(\tau_r L/\mu g)^2=1$. A donut is therefore specified by the pair $(R,\beta)$. On the donut the steering angle is, by \eqref{eq:tanphi},
\begin{equation}\label{eq:kappa}
\tan\varphi=\kappa^*,\qquad \kappa^*=\frac{L/R-\sin\beta}{\cos\beta},
\end{equation}
so the front wheels are turned against the turn when $\sin\beta>L/R$ and into the turn when $\sin\beta<L/R$. The angle $\delta$ grows at the rate $\omega$.

\section{Five-state error model}\label{sec:err}

The errors of the states and inputs relative to the donut $(R,\beta)$ are
\begin{subequations}\label{eq:errors}
\begin{align}
\tilde\rho &= \rho-R, \label{eq:err-rho}\\
\tilde\gamma &= \gamma-\Big(\frac{\pi}{2}-\beta\Big), \label{eq:err-gamma}\\
\tilde v &= v_b+V\sin\beta, \label{eq:err-v}\\
\tilde u &= u_b-V\cos\beta, \label{eq:err-u}\\
\tilde r &= r_b-\omega, \label{eq:err-r}\\
\tilde\tau_u &= \tau_u-\tau_{\max}\sin\beta, \\
\tilde\tau_r &= \tau_r-\frac{\mu g}{L}\cos\beta .
\end{align}
\end{subequations}
Substituting \eqref{eq:errors} in the drift model \eqref{eq:drift-model} gives, with no approximation,
\begin{subequations}\label{eq:err-model}
\begin{align}
\dot{\tilde\rho} &= V\sin\tilde\gamma - \tilde u\,\sin(\beta-\tilde\gamma) - \tilde v\,\cos(\beta-\tilde\gamma), \label{eq:e-rho}\\
\dot{\tilde\gamma} &= \frac{V\cos\tilde\gamma + \tilde u\,\cos(\beta-\tilde\gamma) - \tilde v\,\sin(\beta-\tilde\gamma)}{R+\tilde\rho} \notag\\
&\quad - \omega - \tilde r, \label{eq:e-gamma}\\
\dot{\tilde v} &= -\omega\,\tilde u - V\cos\beta\;\tilde r - \tilde u\,\tilde r + \Delta\sigma(\tilde\tau_u), \label{eq:e-v}\\
\dot{\tilde u} &= \omega\,\tilde v + (2\ell_r\omega - V\sin\beta)\,\tilde r + \tilde v\,\tilde r + \ell_r\tilde r^{2} \notag\\
&\quad - \frac{\ell_r}{L}\,\mu g\cos\beta\;\Delta\kappa + \tilde\tau_u - \ell_r\,(\kappa^*+\Delta\kappa)\,\tilde\tau_r, \label{eq:e-u}\\
\dot{\tilde r} &= -\frac{1}{L}\,\Delta\sigma(\tilde\tau_u) + \tilde\tau_r, \label{eq:e-r}
\end{align}
\end{subequations}
where
\begin{subequations}\label{eq:deltas}
\begin{align}
\Delta\sigma(\tilde\tau_u) &= \mu g\bigg[\sqrt{1-\Big(\sin\beta+\frac{\tilde\tau_u}{\tau_{\max}}\Big)^{2}}-\cos\beta\bigg], \label{eq:dsigma}\\
\Delta\kappa(\tilde u,\tilde v,\tilde r) &= \frac{-V\sin\beta+\tilde v + L(\omega+\tilde r)}{V\cos\beta+\tilde u} - \kappa^* . \label{eq:dkappa}
\end{align}
\end{subequations}
The function $\Delta\sigma$ is the change in the sway damping caused by the throttle error, and $\Delta\kappa$ is the change in the tangent of the steering angle caused by the speed errors. Both are zero at the donut.

The control problem is the stabilization of the origin of \eqref{eq:err-model}: five states $(\tilde\rho,\tilde\gamma,\tilde v,\tilde u,\tilde r)$, two inputs $(\tilde\tau_u,\tilde\tau_r)$. The model \eqref{eq:err-model} is valid while the car stays in the drift condition \eqref{eq:drift} with $v_b<0$, $u_b>0$, and while $|\sin\beta+\tilde\tau_u/\tau_{\max}|<1$. The linearization of \eqref{eq:err-model} and a linear control law for it are in Section \ref{sec:lqr}, and its eigenvalues and its controllability are in Appendix \ref{app:lin}.

\section{Backstepping stabilization of the donut}\label{sec:bs}

The drift model has three velocity states and two inputs, as the surface vessel of \cite{ship} has. In this section the donut center error is introduced as the output, the two combinations of the velocity errors that act on it are identified as its virtual inputs, and the remaining velocity error is transformed into a state on which the inputs do not act to first order. The backstepping design that follows is not a succession of steps along one chain of states. It is a single step of backstepping in which the virtual input is a vector, with two components that are coupled and are designed jointly. The changes of variables are shown in Fig.~\ref{fig:transforms}, guiding the reader through the progression from the original model \eqref{eq:err-model} to \eqref{eq:out-model}, to \eqref{eq:vi-model}, to \eqref{eq:eps-dyn}, on which the backstepping design is performed.

\subsection{State transformations and model for backstepping}\label{sec:bs-transf}

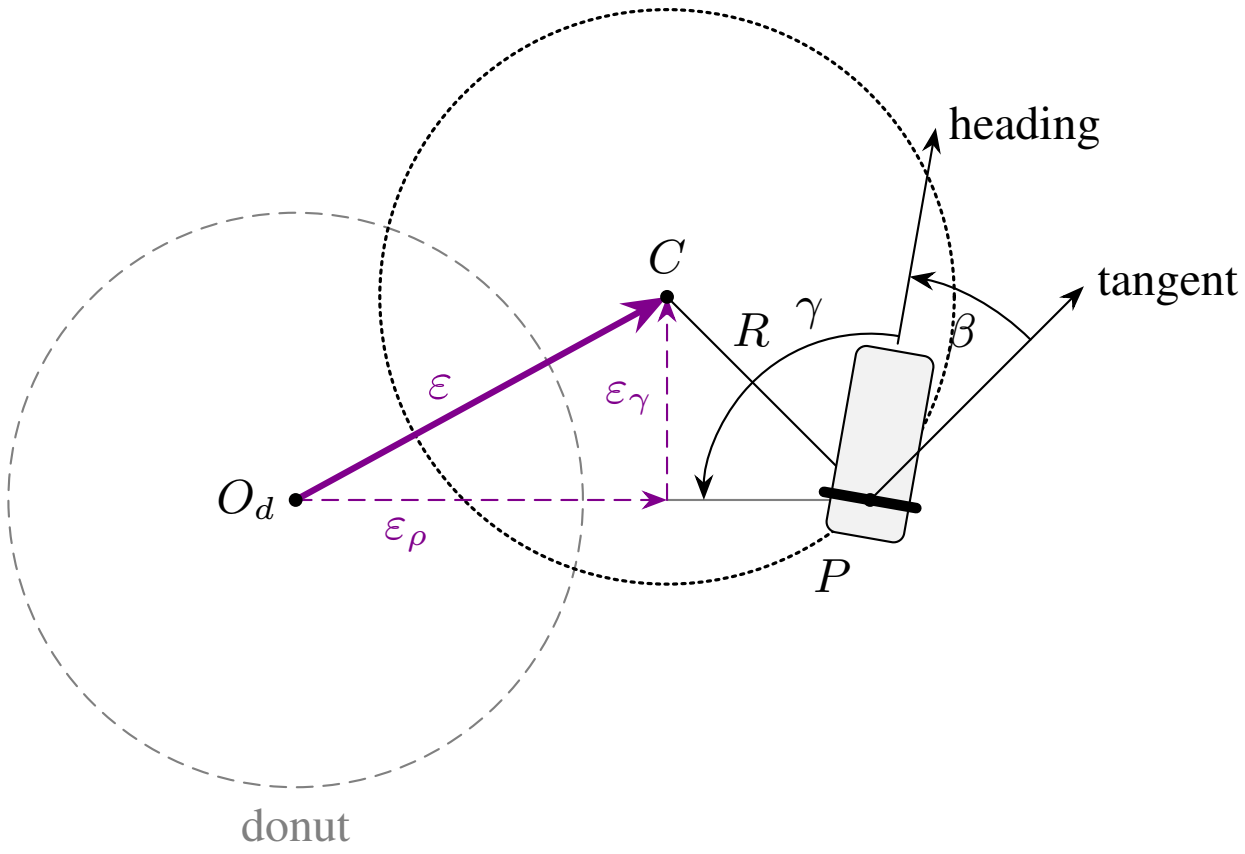
\begin{figure}[t]
\centering
\begin{tikzpicture}[>=Stealth,line cap=round,line join=round]
\def\R{1.9}\def\hd{80}\def\tg{45}\def\pc{135}
\coordinate (O) at (0,0);
\coordinate (P) at (2*\R,0);
\coordinate (C) at ($(P)+(\pc:\R)$);
\coordinate (F) at ($(O)!(C)!(P)$);
\draw[densely dashed,gray] (O) circle (\R);
\draw[densely dotted,semithick] (C) circle (\R);
\draw[gray] (F) -- (P);
\draw (P) -- (C) node[pos=0.72,above right=-2pt,font=\small] {$R$};
\begin{scope}[shift={(P)},rotate=\hd]
 \draw[fill=black!5,rounded corners=2pt] (-0.25,-0.26) rectangle (1.0,0.26);
 \draw[line width=2pt] (0,-0.31) -- (0,0.31);
\end{scope}
\draw[->] ($(P)+(\hd:1.05)$) -- ($(P)+(\hd:2.5)$) node[right=-1pt,font=\small] {heading};
\draw[->] (P) -- ($(P)+(\tg:2.0)$) node[right=-1pt,font=\small] {tangent};
\draw[->] ($(P)+(\tg:1.5)$) arc (\tg:\hd:1.5);
\node[font=\small] at ($(P)+(61:1.25)$) {$\beta$};
\draw[->] ($(P)+(\hd:1.1)$) arc (\hd:180:1.1);
\node[font=\small] at ($(P)+(108:1.3)$) {$\gamma$};
\draw[dkpurple,densely dashed,->] (O) -- (F) node[pos=0.3,below,font=\small] {$\varepsilon_\rho$};
\draw[dkpurple,densely dashed,->] (F) -- (C) node[midway,left=-1pt,font=\small] {$\varepsilon_\gamma$};
\draw[dkpurple,very thick,->] (O) -- (C) node[pos=0.45,above left=-2pt] {$\varepsilon$};
\fill (O) circle (1.3pt) node[left,font=\small] {$O_d$};
\fill (C) circle (1.3pt) node[above=1pt,font=\small] {$C$};
\fill (P) circle (1.3pt);
\node[font=\small] at ($(P)+(-0.25,-0.5)$) {$P$};
\node[gray,font=\small] at (-90:\R+0.25) {donut};
\end{tikzpicture}
\caption{The donut center error $\varepsilon=(\varepsilon_\rho,\varepsilon_\gamma)$ of \eqref{eq:eps}: the vector from the donut's center $O_d$ to the center $C$ of the circle that has the donut's radius $R$, passes through $P$, and has, at $P$, a tangent that makes an angle with the car's heading equal to the donut's sideslip angle $\beta$. The components $\varepsilon_\rho$ and $\varepsilon_\gamma$ are along and across the line from $O_d$ to $P$.}
\label{fig:dce}
\end{figure}

\subsubsection{Output}
The output is the donut center error (Fig.~\ref{fig:dce}): the vector from the donut's center $O_d$ to the center of the circle that has the donut's radius $R$, passes through $P$, and has, at $P$, a tangent that makes an angle with the car's heading equal to the donut's sideslip angle $\beta$. Its components along and across the line from $O_d$ to $P$ are
\begin{subequations}\label{eq:eps}
\begin{align}
\textcolor{dkpurple}{\varepsilon_\rho}&\textcolor{dkpurple}{{}=\tilde\rho+R\,(1-\cos\tilde\gamma),} \label{eq:eps-rho}\\
\textcolor{dkpurple}{\varepsilon_\gamma}&\textcolor{dkpurple}{{}=R\,\sin\tilde\gamma,} \label{eq:eps-gamma}
\end{align}
\end{subequations}
with the inverse, for $|\tilde\gamma|<\pi/2$,
\begin{subequations}\label{eq:eps-inv}
\begin{align}
\tilde\rho&=\varepsilon_\rho-R+\sqrt{R^2-\varepsilon_\gamma^2}, \label{eq:epsi-rho}\\
\tilde\gamma&=\arcsin\frac{\varepsilon_\gamma}{R}. \label{eq:epsi-gamma}
\end{align}
\end{subequations}
Both components are lengths, and to first order $\varepsilon_\rho=\tilde\rho$ and $\varepsilon_\gamma=R\,\tilde\gamma$. In the states $(\varepsilon_\rho,\varepsilon_\gamma,\tilde v,\tilde u,\tilde r)$ the error model \eqref{eq:err-model} is, with no approximation,
\begin{subequations}\label{eq:out-model}
\begin{align}
\dot\varepsilon_\rho&=\Omega\,\varepsilon_\gamma-\textcolor{red}{\big[\tilde u\sin(\beta-\tilde\gamma)+\tilde v\cos(\beta-\tilde\gamma)\big]} \notag\\
&\quad-\varepsilon_\gamma\,\textcolor{red}{\Big[\tilde r-\frac{\tilde u\cos(\beta-\tilde\gamma)-\tilde v\sin(\beta-\tilde\gamma)}{\rho}\Big]}, \label{eq:out-rho}\\
\dot\varepsilon_\gamma&=-\Omega\,\varepsilon_\rho \notag\\
&\quad-\sqrt{R^2-\varepsilon_\gamma^2}\;\textcolor{red}{\Big[\tilde r-\frac{\tilde u\cos(\beta-\tilde\gamma)-\tilde v\sin(\beta-\tilde\gamma)}{\rho}\Big]}, \label{eq:out-gamma}\\
\dot{\tilde v} &= -\omega\,\tilde u - V\cos\beta\;\tilde r - \tilde u\,\tilde r + \Delta\sigma(\tilde\tau_u), \label{eq:out-v}\\
\dot{\tilde u} &= \omega\,\tilde v + (2\ell_r\omega - V\sin\beta)\,\tilde r + \tilde v\,\tilde r + \ell_r\tilde r^{2} \notag\\
&\quad - \frac{\ell_r}{L}\,\mu g\cos\beta\;\Delta\kappa + \tilde\tau_u - \ell_r\,(\kappa^*+\Delta\kappa)\,\tilde\tau_r, \label{eq:out-u}\\
\dot{\tilde r} &= -\frac{1}{L}\,\Delta\sigma(\tilde\tau_u) + \tilde\tau_r, \label{eq:out-r}
\end{align}
\end{subequations}
where
\begin{subequations}\label{eq:Omega-rho}
\begin{align}
\Omega&=\omega\,\frac{\sqrt{R^2-\varepsilon_\gamma^2}}{\rho}, \label{eq:Omega}\\
\rho&=\varepsilon_\rho+\sqrt{R^2-\varepsilon_\gamma^2}>0, \label{eq:rho-eps}
\end{align}
\end{subequations}
and $\tilde\gamma$ is \eqref{eq:epsi-gamma}. The distance $\rho=R+\tilde\rho$ of $P$ from $O_d$ is written in \eqref{eq:rho-eps} in the new states, and $\Omega$ equals $\omega$ on the donut.

\subsubsection{Virtual inputs}
The velocity errors act on $\varepsilon_\rho$ and $\varepsilon_\gamma$ in \eqref{eq:out-rho}, \eqref{eq:out-gamma} only through the two combinations in red. With
\begin{subequations}\label{eq:T}
\begin{align}
\textcolor{dkpurple}{e_n}&\textcolor{dkpurple}{{}=\tilde u\,\sin(\beta-\tilde\gamma)+\tilde v\,\cos(\beta-\tilde\gamma),} \label{eq:T-en}\\
\textcolor{dkpurple}{\varpi}&\textcolor{dkpurple}{{}=R\,\tilde r-\frac{R}{\rho}\,e_t,} \label{eq:T-w}
\end{align}
\end{subequations}
where
\begin{equation}\label{eq:T-et}
e_t=\tilde u\,\cos(\beta-\tilde\gamma)-\tilde v\,\sin(\beta-\tilde\gamma),
\end{equation}
the first combination is $e_n$ and the second is $\varpi/R$. The quantities $e_n$ and $e_t$ are the components of the velocity error of $P$ toward the donut center $O_d$ and along the counterclockwise tangent. The quantity $\varpi$ is $R$ times the error of the rate at which the car turns relative to the line from $P$ to $O_d$, so that $e_n$ and $\varpi$ are speeds. In the states $(\varepsilon_\rho,\varepsilon_\gamma,e_n,\varpi,\tilde v)$ the error model \eqref{eq:err-model} is, with no approximation,
\begin{subequations}\label{eq:vi-model}
\begin{align}
\dot\varepsilon_\rho&=\Omega\,\varepsilon_\gamma-\textcolor{red}{e_n}-\frac{\varepsilon_\gamma}{R}\,\textcolor{red}{\varpi}, \label{eq:vi-rho}\\
\dot\varepsilon_\gamma&=-\Omega\,\varepsilon_\rho-\frac{\sqrt{R^2-\varepsilon_\gamma^2}}{R}\;\textcolor{red}{\varpi}, \label{eq:vi-gamma}\\
\dot e_n&=\phi_n+\textcolor{red}{a_n}, \label{eq:vi-en}\\
\dot\varpi&=\phi_\varpi+\textcolor{red}{a_\varpi}, \label{eq:vi-w}\\
\dot{\tilde v} &= -\omega\,\tilde u - V\cos\beta\;\tilde r - \tilde u\,\tilde r + \Delta\sigma(\tilde\tau_u), \label{eq:vi-v}
\end{align}
\end{subequations}
where
\begin{subequations}\label{eq:phis}
\begin{align}
a_n&=\big(\tau_u-\ell_r\kappa\,\tau_r\big)\cos\gamma+\sigma(\tau_u)\,\sin\gamma, \label{eq:an-def}\\
a_\varpi&=R\,\bigg[\tau_r-\frac{\sigma(\tau_u)}{L} \notag\\
&\qquad-\frac{\big(\tau_u-\ell_r\kappa\,\tau_r\big)\sin\gamma-\sigma(\tau_u)\,\cos\gamma}{\rho}\bigg], \label{eq:aw-def}\\
\phi_n&=-\frac{s^2}{\rho}+\ell_r r_b^2\cos\gamma+V\cos\tilde\gamma\;\phi_\gamma, \label{eq:phi-n}\\
\phi_\varpi&=\frac{R}{\rho}\Big[\frac{V\cos\tilde\gamma}{\rho}\,\nu-\frac{2\nu s}{\rho}-\ell_r r_b^2\sin\gamma \notag\\
&\qquad\quad-V\sin\tilde\gamma\;\phi_\gamma\Big], \label{eq:phi-w}\\
\phi_\rho&=V\sin\tilde\gamma-e_n, \label{eq:bs-rho}\\
\phi_\gamma&=\frac{V\cos\tilde\gamma}{\rho}-\omega-\frac{\varpi}{R}, \label{eq:bs-gamma}\\
\nu&=e_n-V\sin\tilde\gamma, \label{eq:nu}\\
s&=e_t+V\cos\tilde\gamma, \label{eq:s}\\
\kappa&=\frac{-V\sin\beta+\tilde v+L\,r_b}{V\cos\beta+\tilde u}, \label{eq:kap}\\
\gamma&=\frac{\pi}{2}-\beta+\tilde\gamma, \label{eq:gamma-back}\\
r_b&=\omega+\tilde r, \label{eq:r-back}
\end{align}
\end{subequations}
and $\tilde u=\big(e_n-\tilde v\cos(\beta-\tilde\gamma)\big)/\sin(\beta-\tilde\gamma)$, $e_t=\big(e_n\cos(\beta-\tilde\gamma)-\tilde v\big)/\sin(\beta-\tilde\gamma)$, $\tilde r=\varpi/R+e_t/\rho$. The functions $\phi_\rho$ and $\phi_\gamma$ are the derivatives of $\tilde\rho$ and $\tilde\gamma$, the speeds $\nu$ and $s$ are those of $P$ toward $O_d$ and along the tangent, and $\kappa$ is the tangent of the steering angle.

The terms in red are the virtual inputs and the inputs: $e_n$ and $\varpi$ are the virtual inputs to $\varepsilon_\rho$ and $\varepsilon_\gamma$, and $a_n$ and $a_\varpi$ are the inputs to $e_n$ and $\varpi$. The throttle and the steering can give $a_n$ and $a_\varpi$ any pair of values within the friction circle of the rear tires, and Theorem \ref{prop:bs} solves \eqref{eq:an-def}, \eqref{eq:aw-def} for $(\tau_u,\tau_r)$ in closed form. The throttle enters twice, as the longitudinal force $\tau_u$ and as the lateral friction $\sigma(\tau_u)$ of the rear tires.

\subsubsection{Zero dynamics}
The throttle acts on the remaining velocity error $\tilde v$ in \eqref{eq:vi-v} to first order, through $\Delta\sigma(\tilde\tau_u)$. We transform $\tilde v$ into a zero dynamics state, defined in a manner that makes its ODE input-free to the first order:
\begin{equation}\label{eq:T-z}
\textcolor{dkgreen}{\zeta=N_1\,e_n+N_2\,e_t+\ell_r\kappa^*\,\tilde r,}
\end{equation}
where
\begin{subequations}\label{eq:T-aux}
\begin{align}
N_1&=\frac{\ell_f}{L\sin\beta}+\frac{\ell_r}{R}, \label{eq:N1}\\
N_2&=\frac{\ell_r\,(R-L\sin\beta)}{R\,L\cos\beta}, \label{eq:N2}
\end{align}
\end{subequations}
and $\zeta$ is a speed. The velocity errors are recovered from $(e_n,\varpi,\zeta)$ by
\begin{subequations}\label{eq:Tinv}
\begin{align}
\tilde u&=e_n\,\sin(\beta-\tilde\gamma)+e_t\,\cos(\beta-\tilde\gamma), \label{eq:Ti-u}\\
\tilde v&=e_n\,\cos(\beta-\tilde\gamma)-e_t\,\sin(\beta-\tilde\gamma), \label{eq:Ti-v}\\
\tilde r&=\frac{e_t}{\rho}+\frac{\varpi}{R}, \label{eq:Ti-r}
\end{align}
\end{subequations}
where
\begin{equation}\label{eq:Ti-et}
e_t=\frac{\zeta-N_1\,e_n-\dfrac{\ell_r\kappa^*}{R}\,\varpi}{N_2+\dfrac{\ell_r\kappa^*}{\rho}} .
\end{equation}
In the states $(\varepsilon_\rho,\varepsilon_\gamma,e_n,\varpi,\zeta)$ the error model \eqref{eq:err-model} is, with no approximation,
\begin{subequations}\label{eq:eps-dyn}
\begin{align}
\dot\varepsilon_\rho&=\Omega\,\varepsilon_\gamma-\textcolor{red}{e_n}-\frac{\varepsilon_\gamma}{R}\,\textcolor{red}{\varpi}, \label{eq:epsd-rho}\\
\dot\varepsilon_\gamma&=-\Omega\,\varepsilon_\rho-\frac{\sqrt{R^2-\varepsilon_\gamma^2}}{R}\;\textcolor{red}{\varpi}, \label{eq:epsd-gamma}\\
\dot e_n&=\phi_n+\textcolor{red}{a_n}, \label{eq:epsd-en}\\
\dot\varpi&=\phi_\varpi+\textcolor{red}{a_\varpi}, \label{eq:epsd-w}\\
\textcolor{dkgreen}{\dot\zeta}&\textcolor{dkgreen}{{}=\lambda_0\,\big(\zeta-N_1\,e_n\big)+h_\varpi\,\varpi+\Delta_\zeta,} \label{eq:epsd-z}
\end{align}
\end{subequations}
where
\begin{subequations}\label{eq:lam0}
\begin{align}
\Delta_\zeta(\tilde\tau_u,\tilde\tau_r)&=\phi_\zeta+N_1\,a_n+\frac{\ell_r\kappa^*}{R}\,a_\varpi \notag\\
&\quad+\Big(N_2+\frac{\ell_r\kappa^*}{\rho}\Big)\Big[\big(\tau_u-\ell_r\kappa\,\tau_r\big)\sin\gamma \notag\\
&\qquad-\sigma(\tau_u)\cos\gamma\Big] \notag\\
&\quad-\lambda_0\big(\zeta-N_1\,e_n\big)-h_\varpi\,\varpi, \label{eq:Delta}\\
\phi_\zeta&=N_1\,\phi_n+N_2\Big[\frac{\nu s}{\rho}+\ell_r r_b^2\sin\gamma+V\sin\tilde\gamma\;\phi_\gamma\Big], \label{eq:phi-z}\\
\lambda_0&=-\frac{2\ell_f}{\ell_r}\cdot\frac{R^2}{R_f^2}\cdot\frac{\omega}{\tan\beta}, \label{eq:lam0-a}\\
h_\varpi&=\frac{\ell_f}{L}\cdot\frac{L^2-R^2}{R_f^2}\cdot\frac{\omega}{\sin\beta}, \label{eq:hw}\\
R_f^2&=R^2-2RL\sin\beta+L^2, \label{eq:Rf}
\end{align}
\end{subequations}
with the input errors $\tilde\tau_u$, $\tilde\tau_r$ of \eqref{eq:errors}, and $R_f$ is the distance from $O_d$ to the front axle on the donut. At the origin of the states $(\varepsilon_\rho,\varepsilon_\gamma,e_n,\varpi,\zeta)$,
\begin{equation}\label{eq:Delta-zero}
\Delta_\zeta(0,0)=0,\qquad \frac{\partial\Delta_\zeta}{\partial\tilde\tau_u}(0,0)=0,\qquad \frac{\partial\Delta_\zeta}{\partial\tilde\tau_r}(0,0)=0,
\end{equation}
and the first partial derivatives of $\Delta_\zeta(0,0)$ with respect to the five states are zero. The inputs therefore enter \eqref{eq:epsd-z}, in green, only at second order. The state $\zeta$ is driven by $e_n$ and $\varpi$ and decays at the rate $-\lambda_0>0$ on every donut, as the sway speed of the vessel in \cite{ship} is driven by the surge speed and the yaw rate and decays by its damping. No step of backstepping is needed for $\zeta$. This is the structure of Fig.~\ref{fig:paths}(b).

\begin{figure}[t]
\centering
\begin{tikzpicture}[
  box/.style={draw,rounded corners=3pt,line width=0.6pt,inner xsep=9pt,inner ysep=7pt,align=center},
  arr/.style={->,line width=0.8pt,>=stealth}]
\node[box] (c0) at (0,0) {$\begin{array}{c}\varepsilon\\[3pt] \eta\end{array}$};
\node[box] (c1) at (4.6,0) {$\begin{array}{c}\varepsilon\\[3pt] \textcolor{dkpurple}{z}\end{array}$};
\draw[arr] (c0) -- node[above,font=\small] {backstepping} node[below,font=\small] {$z=\eta-K\varepsilon$} (c1);
\end{tikzpicture}
\caption{The step of vector backstepping, from the states $(\varepsilon,\eta)$ of the vector strict-feedback form \eqref{eq:vec} to the states $(\varepsilon,z)$ of the target system \eqref{eq:vec-cl}.}
\label{fig:vecbs}
\end{figure}
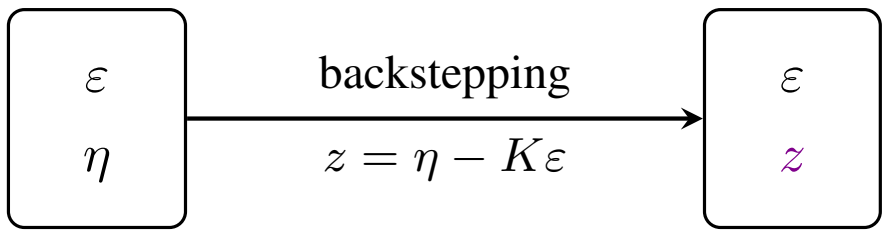

\subsubsection{Vector backstepping}
With the donut center error $\varepsilon=(\varepsilon_\rho,\varepsilon_\gamma)$, the virtual inputs $\eta=(e_n,\varpi)$, the input terms $a=(a_n,a_\varpi)$ and $\phi=(\phi_n,\phi_\varpi)$, the equations \eqref{eq:epsd-rho}--\eqref{eq:epsd-w} are
\begin{subequations}\label{eq:vec}
\begin{align}
\dot\varepsilon&=\Omega\,J\,\varepsilon-G(\varepsilon)\,\textcolor{red}{\eta}, \label{eq:vec-eps}\\
\dot\eta&=\phi+\textcolor{red}{a}, \label{eq:vec-eta}
\end{align}
\end{subequations}
where
\begin{equation}\label{eq:JG}
J=\begin{bmatrix}0&1\\-1&0\end{bmatrix},\quad
G(\varepsilon)=\begin{bmatrix}1&\dfrac{\varepsilon_\gamma}{R}\\[8pt]0&\dfrac{\sqrt{R^2-\varepsilon_\gamma^2}}{R}\end{bmatrix}.
\end{equation}
This is a strict-feedback form in which the virtual input and the input are vectors, the vectorial strict-feedback form of \cite{skjetne02}, and the design is one step of vectorial backstepping, a name from the control of ships \cite{fossen98}. Two properties of \eqref{eq:vec-eps} set the virtual input. The matrix $J$ rotates the displacement $\varepsilon$ and does not change its length, so the function
\begin{equation}\label{eq:U}
U=\frac{|\varepsilon|^2}{2R^2}=\frac{\varepsilon_\rho^2+\varepsilon_\gamma^2}{2R^2}
\end{equation}
has the derivative
\begin{equation}\label{eq:Udot-vec}
\dot U=-\frac{\varepsilon^\top G\,\eta}{R^2}=-\frac{1}{R^2}\Big[\varepsilon_\rho\,e_n+\frac{\rho}{R}\,\varepsilon_\gamma\,\varpi\Big],
\end{equation}
because $G^\top\varepsilon=\big(\varepsilon_\rho,\ (\rho/R)\,\varepsilon_\gamma\big)$. With $\rho>0$, each virtual input acts on its own position error with a fixed sign, although $\varpi$ enters both equations. The virtual input $\eta=K\varepsilon$, with $K=\operatorname{diag}(k_\rho,k_\gamma)$, therefore gives
\begin{equation}\label{eq:Udot-K}
\dot U=-\frac{\varepsilon^\top G\,K\,\varepsilon}{R^2}=-\frac{1}{R^2}\Big[k_\rho\,\varepsilon_\rho^2+k_\gamma\,\frac{\rho}{R}\,\varepsilon_\gamma^2\Big].
\end{equation}
It damps both position errors, and it neither cancels the rotation nor inverts $G$, whereas the virtual input of \cite{skjetne02} inverts the input matrix. The backstepping error is $z=\eta-K\varepsilon$, and one step assigns $a$ (Fig.~\ref{fig:vecbs}). The two components of $a$ are coupled once more through the inputs, since $\tau_u$ and $\tau_r$ both enter \eqref{eq:an-def} and \eqref{eq:aw-def}, and these two equations are solved for the two inputs together.

\subsection{Control law}\label{sec:bs-law}

\begin{theorem}[Backstepping stabilization of the donut]\label{prop:bs}
Let the donut $(R,\beta)$ satisfy \eqref{eq:beta-drift} with strict inequality. The error model \eqref{eq:err-model} is locally exponentially stable under the control law
\begin{subequations}\label{eq:bs-law}
\begin{align}
\tau_u&=\tau_{\max}\sin\theta, \label{eq:law-u}\\
\tau_r&=\frac{1}{D}\Big[\frac{\tau_{\max}\sin\gamma}{\rho}\,\sin\theta+\mu g\Big(\frac1L-\frac{\cos\gamma}{\rho}\Big)\cos\theta \notag\\
&\qquad\quad+\frac{a_\varpi}{R}\Big], \label{eq:law-r}
\end{align}
\end{subequations}
where
\begin{subequations}\label{eq:law-aux}
\begin{align}
\theta&=\arctan\frac{A}{B}+\arccos\frac{C}{\sqrt{A^2+B^2}}, \label{eq:theta}\\
A&=\tau_{\max}\cos\gamma, \label{eq:lawA}\\
B&=\mu g\Big[\sin\gamma+\ell_r\kappa\Big(\frac1\rho-\frac{\cos\gamma}{L}\Big)\Big], \label{eq:lawB}\\
C&=D\,a_n+\frac{\ell_r\kappa\cos\gamma}{R}\;a_\varpi, \label{eq:lawC}\\
D&=1+\frac{\ell_r\kappa\sin\gamma}{\rho}, \label{eq:lawD}\\
a_n&=-c_n z_n+\omega^2\varepsilon_\rho-\phi_n+k_\rho\big(\phi_\rho+\varepsilon_\gamma\,\phi_\gamma\big), \label{eq:an}\\
a_\varpi&=-c_\varpi z_\varpi+\omega^2\,\frac{\rho}{R}\,\varepsilon_\gamma-\phi_\varpi+k_\gamma\,\sqrt{R^2-\varepsilon_\gamma^2}\;\phi_\gamma, \label{eq:aw}\\
\textcolor{dkpurple}{z_n}&\textcolor{dkpurple}{{}=e_n-k_\rho\,\varepsilon_\rho,} \label{eq:zn}\\
\textcolor{dkpurple}{z_\varpi}&\textcolor{dkpurple}{{}=\varpi-k_\gamma\,\varepsilon_\gamma,} \label{eq:zw}
\end{align}
\end{subequations}
with $\varepsilon_\rho$, $\varepsilon_\gamma$ of \eqref{eq:eps}, the functions $\phi_\rho$, $\phi_\gamma$, $\phi_n$, $\phi_\varpi$ of \eqref{eq:phis}, and the gains $k_\rho,k_\gamma,c_n,c_\varpi>0$.
\end{theorem}

The proof is in Appendix \ref{app:proof}.

\begin{remark}[Implementation of the control law \eqref{eq:bs-law}]\label{rem:impl}
The control law \eqref{eq:bs-law} is computed from the measured states $(\rho,\gamma,v_b,u_b,r_b)$, the parameters $m$, $\ell_f$, $\ell_r$, $\mu$, $g$ of the car, the donut $(R,\beta)$, and the gains $k_\rho$, $k_\gamma$, $c_n$, $c_\varpi$, by the thirty expressions listed in Appendix \ref{app:impl}. They are evaluated in the order listed, and each uses only the measured states, the constants, and the expressions before it. The last group follows from \eqref{eq:inputs} and Assumption \ref{as:front}, by which $\tan\varphi=\kappa$,
\begin{subequations}\label{eq:forces}
\begin{align}
F_x&=m\,\tau_u, \label{eq:Fx}\\
F_f&=m\,\ell_r\,\tau_r\sqrt{1+\kappa^2}. \label{eq:Ff}
\end{align}
\end{subequations}
In \eqref{eq:phi-n}, \eqref{eq:phi-w} and \eqref{eq:lawA}--\eqref{eq:lawD}, the quantities $\rho$, $\gamma$, $r_b$ are the measured states. The state $\zeta$ of \eqref{eq:T-z}, the constants $N_1$, $N_2$, $\lambda_0$, $h_\varpi$, the rate $\Omega$ and the function $\Delta_\zeta$ are not needed for the implementation. All thirty expressions are in closed form, and no equation is solved while the control law runs. The three transformations \eqref{eq:eps}, \eqref{eq:T}, \eqref{eq:T-z}, the step of backstepping \eqref{eq:zn}, \eqref{eq:zw}, and the inversion on the friction circle are carried out in the nesting of these expressions, which is where the content of the design lies.
\end{remark}

\subsection{Interpretation of backstepping design}\label{sec:bs-interp}

In the notation of \eqref{eq:vec}, the input terms \eqref{eq:an}, \eqref{eq:aw} are $a=-\phi+K\big(\Omega J\varepsilon-G\eta\big)-C\,z+\omega^2G^\top\varepsilon$, with $C=\operatorname{diag}(c_n,c_\varpi)$, and with $z=(z_n,z_\varpi)$ of \eqref{eq:zn}, \eqref{eq:zw} the closed loop is the target system
\begin{subequations}\label{eq:vec-cl}
\begin{align}
\dot\varepsilon&=\Omega\,J\,\varepsilon-G\,K\,\varepsilon-G\,z, \label{eq:vec-cl-eps}\\
\dot z&=-C\,z+\omega^2\,G^{\top}\varepsilon, \label{eq:vec-cl-z}
\end{align}
\end{subequations}
together with the equation of $\zeta$. The matrices $-G$ and $G^\top$ couple the two equations with opposite signs, and since $V=R\,\omega$ their products with $\varepsilon$ and $z$ cancel in the derivative of $W=|\varepsilon|^2/(2R^2)+|z|^2/(2V^2)$. The proof of Theorem \ref{prop:bs}, in Appendix \ref{app:proof}, writes \eqref{eq:vec-cl} in components and gives a Lyapunov function for all five states.

\paragraph{Backstepping errors in the errors of the states}
In the errors \eqref{eq:errors} of the states, the two components of $z$, which combine \eqref{eq:T-en}, \eqref{eq:T-w}, \eqref{eq:T-et}, \eqref{eq:eps}, \eqref{eq:zn} and \eqref{eq:zw}, are
\begin{subequations}\label{eq:z-orig}
\begin{align}
z_n&=\tilde u\,\sin(\beta-\tilde\gamma)+\tilde v\,\cos(\beta-\tilde\gamma) \notag\\
&\quad-k_\rho\big[\tilde\rho+R\,(1-\cos\tilde\gamma)\big], \label{eq:z-orig-n}\\
z_\varpi&=R\,\tilde r-R\,\frac{\tilde u\,\cos(\beta-\tilde\gamma)-\tilde v\,\sin(\beta-\tilde\gamma)}{R+\tilde\rho} \notag\\
&\quad-k_\gamma\,R\,\sin\tilde\gamma. \label{eq:z-orig-w}
\end{align}
\end{subequations}
Every part of these two expressions is geometric. The velocity error $(\tilde v,\tilde u)$ of $P$ is rotated by the angle $\beta-\tilde\gamma$, from the axes of the car to the direction toward $O_d$ in \eqref{eq:z-orig-n} and to the tangent in \eqref{eq:z-orig-w}. The tangential component is divided by the distance $R+\tilde\rho$, which makes it the error of the rate at which the line from $P$ to $O_d$ turns, and it is subtracted from the yaw-rate error $\tilde r$. The position errors enter through $\tilde\rho+R\,(1-\cos\tilde\gamma)$ and $R\sin\tilde\gamma$, the two components of the displacement of the center of the circle of radius $R$ through $P$.

The expressions \eqref{eq:z-orig} are transformations of the forward-speed error $\tilde u$ and the yaw-rate error $\tilde r$, and $z=0$ states, in the states of the drift model \eqref{eq:drift-model}, what the longitudinal velocity $u_b$ and the yaw rate $r_b$ are desired to be,
\begin{subequations}\label{eq:des}
\medmuskip=2mu plus 1mu minus 2mu\relax
\begin{align}
u_{\rm des}&=\frac{V\cos(\gamma{+}\beta)-v_b\sin\gamma+k_\rho\big[\rho-R\sin(\gamma{+}\beta)\big]}{\cos\gamma}, \label{eq:u-des}\\
r_{\rm des}&=\frac{V\big[\rho/R-\sin(\gamma{+}\beta)\big]+u_b\sin\gamma-v_b\cos\gamma}{\rho} \notag\\
&\quad-k_\gamma\cos(\gamma+\beta). \label{eq:r-des}
\end{align}
\end{subequations}
Equivalently,
\begin{subequations}\label{eq:des-geo}
\medmuskip=2mu plus 1mu minus 2mu\relax
\begin{align}
&\underbrace{u_b\cos\gamma+v_b\sin\gamma}_{\text{closing speed}}=\underbrace{V\cos(\gamma{+}\beta)}_{\text{drifting car}} \notag\\*
&\hspace{9.5em}+k_\rho\big[\rho-R\sin(\gamma{+}\beta)\big], \label{eq:des-geo-n}\\
&\underbrace{r_b-\frac{u_b\sin\gamma-v_b\cos\gamma}{\rho}}_{\text{relative turn rate}}=\underbrace{\frac{V}{R}-\frac{V\sin(\gamma{+}\beta)}{\rho}}_{\text{drifting car}} \notag\\*
&\hspace{9.5em}-k_\gamma\cos(\gamma{+}\beta). \label{eq:des-geo-w}
\end{align}
\end{subequations}
The strategy is simple in retrospect: the car is asked to move as the drifting car does, a car at the same position and heading that drifts as on the donut, with a correction proportional to each position error, $\varepsilon_\rho=\rho-R\sin(\gamma+\beta)$ and $\varepsilon_\gamma=-R\cos(\gamma+\beta)$. This is linear feedback, in appropriately nonlinear, geometric variables.

\section{Simulations}\label{sec:sim}

The control law \eqref{eq:bs-law} of Theorem \ref{prop:bs} is simulated on the donut with $R=7$~m and $\beta=34^\circ$, on which the front wheels are turned $12^\circ$ against the turn, with the gains $k_\rho=k_\gamma=\omega/2$ and $c_n=c_\varpi=2\omega$. The simulated car is the model of Section \ref{sec:full} under Assumptions \ref{as:Iz} and \ref{as:front} with the complete rear tire force \eqref{eq:fiala}--\eqref{eq:tires}, so the rear tires can regain grip. Its parameters are $m=1500$~kg, $C_r=120$~kN/rad, $\ell_f=1.2$~m, $\ell_r=1.5$~m and $\mu=0.9$. The throttle is limited to $0\le\tau_u\le0.98\,\tau_{\max}$ and the front tire force to $|F_f|\le\mu N_f$.  Where the control law asks for more than the limits of the throttle and of the front tires, the ratio $C/\sqrt{A^2+B^2}$ in \eqref{eq:theta} and the two inputs are held at their limits. Where the angle \eqref{eq:theta} exceeds $\pi/2$, the yaw moment \eqref{eq:law-r} is computed with the friction $\sigma(\tau_u)$ of \eqref{eq:sigma} in place of $\mu g\cos\theta$.

\subsection{LQR design}\label{sec:lqr}

The backstepping design is compared in Section \ref{sec:cmp} with linear feedback designed for the linearization of the error model \eqref{eq:err-model}. With $x=(\tilde\rho,\tilde\gamma,\tilde v,\tilde u,\tilde r)^\top$ and $w=(\tilde\tau_u,\tilde\tau_r)^\top$, the linearization of \eqref{eq:err-model} at the origin is
\begin{equation}\label{eq:lin}
\dot x=Ax+Bw,
\end{equation}
\begin{equation}\label{eq:A}
\setlength{\arraycolsep}{2.5pt}
\begin{gathered}
A=\begin{bmatrix}
0 & V & -\cos\beta & -\sin\beta & 0\\[4pt]
-\dfrac{\omega}{R} & 0 & -\dfrac{\sin\beta}{R} & \dfrac{\cos\beta}{R} & -1\\[8pt]
0 & 0 & 0 & -\omega & -V\cos\beta\\[4pt]
0 & 0 & \dfrac{\ell_f}{L}\,\omega & \dfrac{\ell_r}{L}\,\omega\,\kappa^* & \ell_r\omega-V\sin\beta\\[8pt]
0 & 0 & 0 & 0 & 0
\end{bmatrix},\\[4pt]
B=\begin{bmatrix}
0 & 0\\[4pt]
0 & 0\\[4pt]
-\dfrac{L}{\ell_f}\tan\beta & 0\\[8pt]
1 & -\ell_r\kappa^*\\[4pt]
\dfrac{\tan\beta}{\ell_f} & 1
\end{bmatrix}.
\end{gathered}
\end{equation}

The matrix $A$ is block upper triangular in the grouping of the states into the position errors $(\tilde\rho,\tilde\gamma)$, the speed errors $(\tilde v,\tilde u)$, and the yaw-rate error $\tilde r$. The yaw-rate error is driven by the inputs alone. The speed errors are driven by the yaw-rate error and the inputs. The position errors are driven by the speed errors and the yaw-rate error, and no input enters their equations.

The linear control law is feedback of the five errors through the two inputs. Its gain minimizes a quadratic cost that has no weights to tune: the errors of the states are scaled by the radius, the radian, the speed and the yaw rate of the donut, the errors of the inputs by the limits of the inputs, and time by $1/\omega$. With
\begin{equation}\label{eq:scales}
\begin{aligned}
S_x&=\operatorname{diag}(R,\,1,\,V,\,V,\,\omega),\\
S_w&=\operatorname{diag}\Big(\tau_{\max},\,\frac{\mu g}{L}\Big),
\end{aligned}
\end{equation}
the scaled errors are $\bar x=S_x^{-1}x$ and $\bar w=S_w^{-1}w$, the scaled time is $\bar t=\omega t$, and \eqref{eq:lin} becomes $d\bar x/d\bar t=\bar A\bar x+\bar B\bar w$ with
\begin{equation}\label{eq:AbBb}
\bar A=\frac{1}{\omega}\,S_x^{-1}A\,S_x,\qquad \bar B=\frac{1}{\omega}\,S_x^{-1}B\,S_w .
\end{equation}
The cost is
\begin{equation}\label{eq:cost}
J=\int_0^\infty\big(|\bar x|^2+|\bar w|^2\big)\,d\bar t .
\end{equation}

\begin{proposition}[Local exponential stabilization of the donut by LQR]\label{prop:lqr}
Let the donut $(R,\beta)$ satisfy \eqref{eq:beta-drift} with strict inequality, and let \eqref{eq:ctrb-cond} hold. Under the control law
\begin{subequations}\label{eq:lqr}
\begin{align}
\tau_u&=\tau_{\max}\sin\beta+\tilde\tau_u, \label{eq:lqr-u}\\
\tau_r&=\frac{\mu g}{L}\cos\beta+\tilde\tau_r, \label{eq:lqr-r}\\
\begin{bmatrix}\tilde\tau_u\\[2pt] \tilde\tau_r\end{bmatrix}&=-S_w\,\bar B^\top P\,S_x^{-1}
\begin{bmatrix}\tilde\rho & \tilde\gamma & \tilde v & \tilde u & \tilde r\end{bmatrix}^\top, \label{eq:lqr-K}
\end{align}
\end{subequations}
where $S_x$, $S_w$ are given in \eqref{eq:scales}, $\bar A$, $\bar B$ in \eqref{eq:AbBb}, and $P$ is the symmetric positive definite solution of
\begin{equation}\label{eq:riccati}
\bar A^\top P+P\bar A-P\bar B\bar B^\top P+I=0,
\end{equation}
the origin of the error model \eqref{eq:err-model} is locally exponentially stable.
\end{proposition}

The proof is in Appendix \ref{app:lin}.

The feedback \eqref{eq:lqr-K} minimizes the cost \eqref{eq:cost} for the linearization \eqref{eq:lin}.

\subsection{Comparison of backstepping with LQR and NMPC}\label{sec:cmp}

\begin{figure*}[t]
\centering
\includegraphics[width=0.9\textwidth]{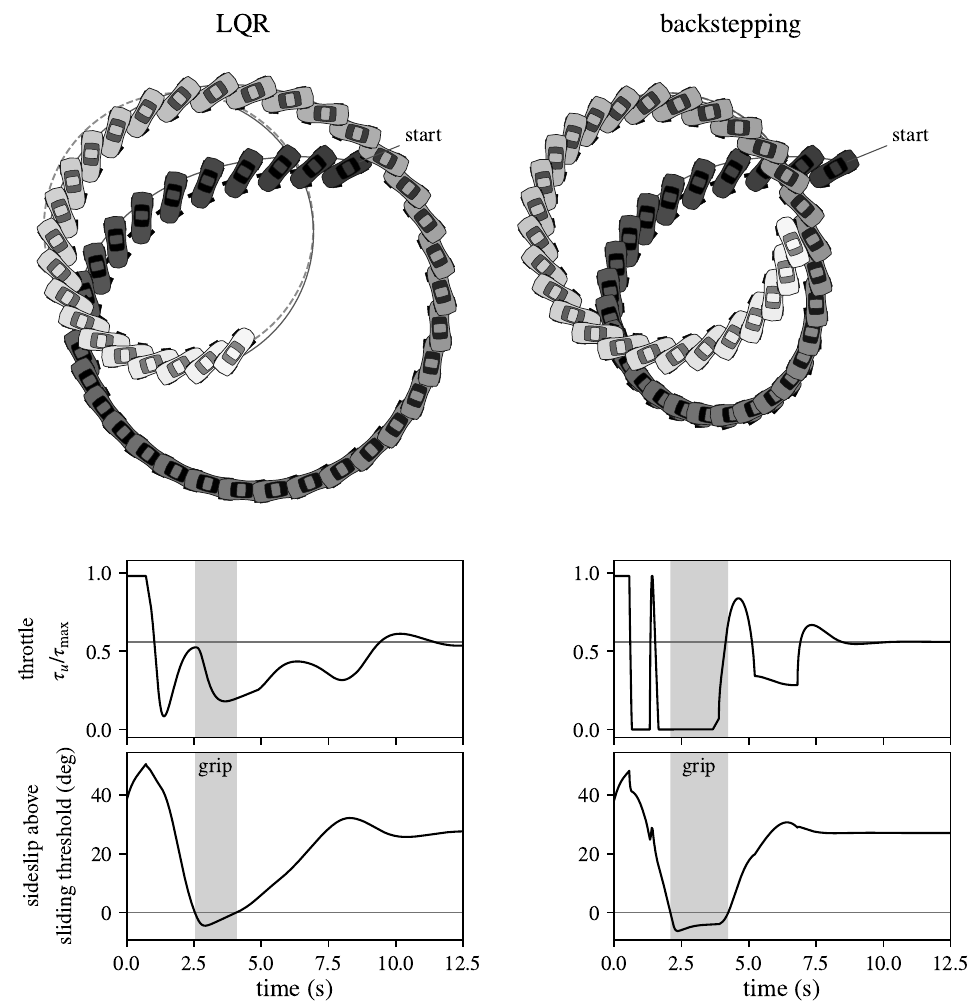}
\caption{The linear control law \eqref{eq:lqr} of Proposition \ref{prop:lqr} (left) and the backstepping control law \eqref{eq:bs-law} of Theorem \ref{prop:bs} (right) from the same initial condition, on the donut with $R=7$~m and $\beta=34^\circ$, dashed. Top: path of $P$, with the car drawn at $60\%$ of its size every $0.2$~s until $10.5$~s, darker earlier. Middle: the throttle $\tau_u$ relative to its limit $\tau_{\max}$; the grey line is its value on the donut. Bottom: the amount by which the rear slip angle $|\alpha_r|$ exceeds the angle $\arctan\big(3\sqrt{(\mu N_r)^2-F_x^2}\,/C_r\big)$ at which the rear tires begin to slide. The car is in the drift condition \eqref{eq:drift} where this amount is positive, and the rear tires grip in the shaded interval, which is repeated in the middle panels.}
\label{fig:cmp}
\end{figure*}

Fig.~\ref{fig:cmp} compares the backstepping control law \eqref{eq:bs-law} of Theorem \ref{prop:bs} with the linear control law \eqref{eq:lqr} of Proposition \ref{prop:lqr}, on the same donut and simulated car, with the gains of Section \ref{sec:sim}. The car starts $3$~m outside the circle at the speed $1.1\,V=8.6$~m/s, with its velocity turned $60^\circ$ inward from the tangent and with $40^\circ$ of sideslip. Under both control laws the car cuts through the interior of the donut, where the rear tires regain grip (lower panels of Fig.~\ref{fig:cmp}), and each control law returns the car to the drift. Under the backstepping control law it swings out to $10.4$~m and is on the donut after about one lap, at $6.8$~s. Under the linear control law it swings out to $15.4$~m and needs a second, wide loop, until $10.8$~s.

\paragraph{Throttle and grip}
The two control laws differ in their use of the throttle. The backstepping control law holds the throttle at zero for most of the interval from $0.6$~s to $3.8$~s, and the linear control law keeps the throttle between $0.1$ and $0.6$ of its limit after the first second (middle panels of Fig.~\ref{fig:cmp}). By \eqref{eq:sigma}, zero throttle gives the rear tires their largest lateral force, and this force turns the car onto the donut. The backstepping control law is built on the friction circle \eqref{eq:sigma} itself, and the linear control law on its slope at the donut.

\paragraph{Throttle of a driver}
A skilled driver holds a drift by easing the throttle and avoids lifting off fully, because a full lift lets the rear tires grip and the driver cannot predict precisely how the car returns from grip. That caution is sound for a driver, who knows the friction circle by feel and senses the sideslip through a body disturbed by the accelerations of the drift. The partial lift of the linear control law is the closer of the two to the driver's action. The backstepping control law lifts off fully, because it evaluates the friction circle \eqref{eq:sigma} at every instant from the measured speeds and yaw rate.

\begin{figure}[t]
\centering
\includegraphics[width=\columnwidth]{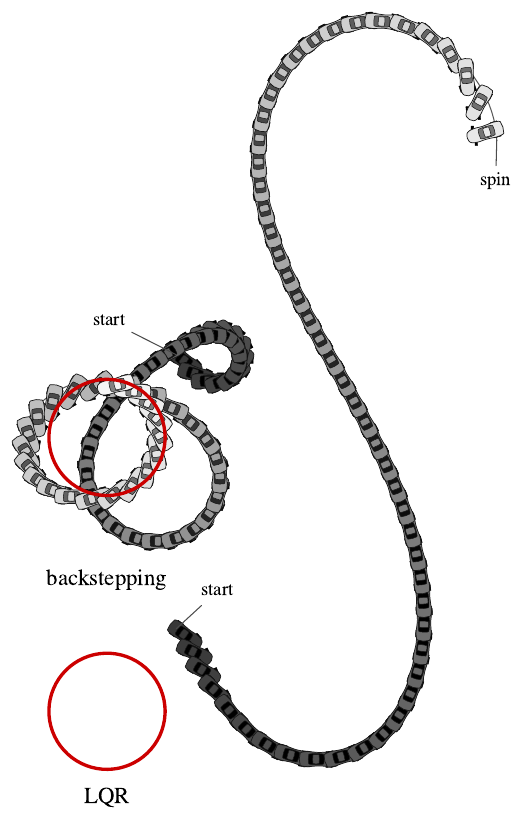}
\caption{The backstepping control law \eqref{eq:bs-law} of Theorem \ref{prop:bs} (upper left) and the linear control law \eqref{eq:lqr} of Proposition \ref{prop:lqr} (lower left and right) from an initial condition with the velocity turned $150^\circ$ from the tangent, on the donut and with the gains of Fig.~\ref{fig:cmp}. The two maneuvers are drawn at the same scale, and the donut is the red circle. The car is drawn at its full size every $0.3$~s, darker earlier.}
\label{fig:fail}
\end{figure}

\paragraph{Large heading error}
In Fig.~\ref{fig:fail} the car starts $6$~m outside the circle with the speed, the sideslip and the yaw rate of the donut, and with its velocity turned $150^\circ$ from the tangent. Four of the five errors are zero or small, and the car is in the drift of the donut, going around $O_d$ the wrong way. To reach the donut the car has to reverse its direction of travel. At the speed $V$ the tightest turn that the tires allow is the donut itself, so the car first has to lose speed, and the model has no brake. Under the backstepping control law the car turns around, moves no farther than $19.1$~m from $O_d$, and is on the donut at $15.6$~s. Under the linear control law the car drives away from the donut, turns clockwise, and spins $83$~m from $O_d$. This outcome is not isolated. In a scan of $135$ initial conditions, with the car $6$, $10$ or $14$~m outside the circle, at $1.3$, $1.6$ or $1.9$ times the speed $V$, with $10^\circ$, $25^\circ$ or $40^\circ$ of sideslip, and with the velocity turned $60^\circ$ or $90^\circ$ outward or $60^\circ$, $90^\circ$ or $120^\circ$ inward from the tangent, the car spins under the linear control law in $59$ cases and reaches the donut under the backstepping control law in all $135$. The scan need not be representative.

\paragraph{Second equilibrium under the linear control law}
The car of Fig.~\ref{fig:fail} leaves because the closed loop of the linear control law \eqref{eq:lqr} has a second equilibrium. On it the car circles $O_d$ counterclockwise at nearly the speed $V$, on a circle of five times the radius, with the tires gripping. There the term of the yaw moment \eqref{eq:lqr-K} proportional to the distance error $\tilde\rho$, which grows without bound, balances the other terms. The second equilibrium is a saddle: four eigenvalues of the linearization are stable and one is unstable, and the unstable manifold leaves the equilibrium along the distance $\rho$. In Fig.~\ref{fig:fail} the car crosses the large circle and departs along the unstable manifold. As the distance grows, the term in $\tilde\rho$ outweighs all the others, and the car turns clockwise, against the direction of both circles. Linear feedback is designed for small errors, and at a large distance error it commands turning in proportion to the distance.

\paragraph{Bounded turning under the backstepping control law}
In \eqref{eq:des-geo-w} the heading enters the desired turn rate through $k_\gamma\cos(\gamma+\beta)$, which no heading error makes larger than $k_\gamma$, and the distance enters through $1/\rho$, so its effect on turning decreases as the car moves away. The distance acts in proportion in \eqref{eq:des-geo-n}, on the desired closing speed. Far from the donut the car is asked to approach faster and is not asked to turn harder. In Fig.~\ref{fig:fail} the backstepping control law holds the throttle at zero from the start, the sliding tires slow the car to half the speed $V$, and at that speed the car turns around next to the donut. The linear control law starts at full throttle, and the car reaches the large circle too fast to remain inside it.

\begin{figure}[t]
\centering
\includegraphics[width=\columnwidth]{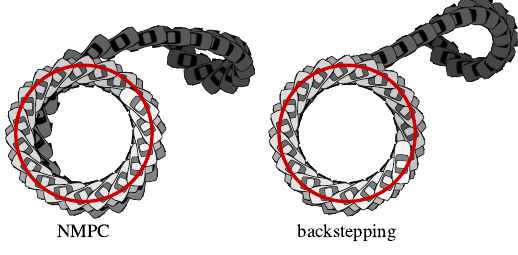}
\caption{A nonlinear MPC with a horizon of $5$~s (left) and the backstepping control law \eqref{eq:bs-law} of Theorem \ref{prop:bs} with the state-dependent gains \eqref{eq:sched} (right), from the initial condition of Fig.~\ref{fig:fail}. The donut is the red circle. The car is drawn at its full size every $0.3$~s, darker earlier.}
\label{fig:mpc}
\end{figure}

\paragraph{Nonlinear MPC}
Fig.~\ref{fig:mpc} compares backstepping with a nonlinear MPC (NMPC) from the initial condition of Fig.~\ref{fig:fail}. The NMPC predicts with the model of the simulated car, complete rear tire force included, over a horizon of $5$~s in $50$ steps. It minimizes the cost \eqref{eq:cost} of the LQR, with $P$ of \eqref{eq:riccati} as the terminal weight and with the heading error $\tilde\gamma$ replaced by $2\sin(\tilde\gamma/2)$, which is periodic in the heading. Its constraints are the limits of the throttle and of the front tire force. The optimization, with $355$ unknowns, is solved every $50$~ms by the interior-point solver IPOPT \cite{wachter06}, called through CasADi \cite{andersson19}, starting from the solution of the previous step.

\paragraph{State-dependent gains}
For Fig.~\ref{fig:mpc} each of the four gains $k\in\{k_\rho,k_\gamma,c_n,c_\varpi\}$ of the control law \eqref{eq:bs-law} is made a function of the position errors \eqref{eq:eps},
\begin{subequations}\label{eq:sched}
\begin{align}
k&=\big(k^{\rm d}\big)^{1-a}\big(k^{\rm f}\big)^{a}, \label{eq:sched-k}\\
a&=\min\bigg\{1,\ \frac{\sqrt{\varepsilon_\rho^2+\varepsilon_\gamma^2}}{2R}\bigg\}, \label{eq:sched-a}
\end{align}
where $k^{\rm d}$ is the value of the gain on the donut and $k^{\rm f}$ is its value for position errors of $2R$ and larger, with
\begin{align}
\big(k_\rho^{\rm d},k_\gamma^{\rm d},c_n^{\rm d},c_\varpi^{\rm d}\big)&=(21.7,\ 53.5,\ 1.0,\ 44.4)\,\omega, \label{eq:sched-d}\\
\big(k_\rho^{\rm f},k_\gamma^{\rm f},c_n^{\rm f},c_\varpi^{\rm f}\big)&=(17.4,\ 0.34,\ 1.0,\ 0.05)\,\omega. \label{eq:sched-f}
\end{align}
\end{subequations}
The values \eqref{eq:sched-d}, \eqref{eq:sched-f} minimize the time to the donut from the initial condition of Fig.~\ref{fig:fail} and are found offline by a Nelder--Mead search. The expressions of Appendix \ref{app:impl} are evaluated with the gains \eqref{eq:sched-k} in place of the constant gains. Far from the donut the heading gain $k_\gamma$ and the turn-rate gain $c_\varpi$ are small, and near the donut they are large: the car turns gently while it is far away and corrects its heading firmly once it is close, which extends the bounded turning of \eqref{eq:des-geo-w}. The gains \eqref{eq:sched-k} differ from their values on the donut by terms of first order in the errors, so the control law differs from \eqref{eq:bs-law} with the constant gains \eqref{eq:sched-d} by terms of second order, and the local exponential stability of Theorem \ref{prop:bs} holds with the gains \eqref{eq:sched}.

\paragraph{Maneuver and computation}
Both control laws of Fig.~\ref{fig:mpc} lift the throttle fully at the start, let the car lose speed, and turn it around next to the donut. The backstepping control law has the car on the donut at $8.3$~s, in $166$ steps of $50$~ms, and the NMPC at $9.6$~s, in $192$ steps. The NMPC obtains its maneuver by optimization at every step, and the backstepping control law from the thirty expressions of Appendix \ref{app:impl}, whose evaluation takes $0.03$~ms. On the same computer, a step of the NMPC takes $39$~ms on average during the approach, which is $1300$ times longer, and its first step takes $151$~ms. All $166$ evaluations of the backstepping control law take $5$~ms together, $3\%$ of the time of the first step of the NMPC. The $192$ steps of the NMPC take $7.45$~s of computation, in which the backstepping control law is evaluated for $2200$ laps of the donut, and $48$ of them take longer than the $50$~ms between steps. A solver tailored to the structure of the problem shortens these times: the real-time NMPC of \cite{liniger15} solves one quadratic program per step, in $15$~ms on average for a horizon of $0.8$~s. The NMPC optimizes subject to the limits of the inputs, whereas the backstepping control law holds the inputs at the limits when it reaches them. The two designs are complementary: an NMPC needs a terminal cost and a local control law, and $W_\zeta$ of \eqref{eq:Wz} and the control law \eqref{eq:bs-law} are candidates for both.

\paragraph{Scope of the comparison}
The maneuvers of Figs.~\ref{fig:cmp} and \ref{fig:fail} and the scan use one set of gains for each control law, and Fig.~\ref{fig:mpc} uses gains found for its initial condition. They are not the outcome of a search for a representative set of gains, and no such set exists: each control law has enough design parameters to be tuned, for a given initial condition, to match the other. The examples are shown for the insight they give into how a nonlinear control law can gain an advantage. They do not rank the designs.

\paragraph{Potential advantages of the backstepping design}
Three features of the control law \eqref{eq:bs-law} come from its structure and hold for every choice of the gains. The first is the friction circle. The control law solves the two input equations \eqref{eq:two-eqs} on the circle \eqref{eq:circle}, so it commands the lateral force that the rear tires have at each throttle. The linear control law uses the tangent to the circle at the donut. The second feature is the geometry. The position errors \eqref{eq:eps} are the displacement of the center of a circle of radius $R$ through $P$, their kinematics \eqref{eq:epsd-rho}, \eqref{eq:epsd-gamma} are a rotation driven by the two virtual inputs, and the centripetal terms in $\phi_n$ and $\phi_\varpi$ of \eqref{eq:phis} are used without approximation. These expressions hold for heading errors up to $90^\circ$ and for speeds far from $V$, while the gain matrix of the linear control law is computed for small errors. The third feature is the function $W$ of \eqref{eq:W}. Its derivative \eqref{eq:Wdot} is negative wherever the control law is defined and the car is in the drift condition, so four of the five states decay from large errors and not only near the donut.

\paragraph{Potential pitfalls of the backstepping design}
The same features carry risks. The control law cancels terms of the model and inverts the friction circle, so it relies on the friction coefficient $\mu$, which enters $\tau_{\max}$, $\sigma$ and $V$ and is the least certain parameter of a car on a road. The equation \eqref{eq:trig} has a solution only while the force that the errors and the gains demand is within the friction circle. Beyond that the inputs are held at their limits, as in Figs.~\ref{fig:cmp} and \ref{fig:fail}, and Theorem \ref{prop:bs} does not apply. Because the control law asks for the full lateral force when the errors are large, it lifts the throttle fully and can take the car out of the drift condition, as in Fig.~\ref{fig:cmp}. The fifth state $\zeta$ is not in $W$. Its decay rate $\lambda_0$ of \eqref{eq:lam0} is fixed by the donut and the car and no gain changes it, whereas the linear control law moves all five eigenvalues. The control law also consists of the thirty expressions of Remark \ref{rem:impl}, with divisions by $\rho$, $u_b$ and $D$, and measurement noise passes through all of them.

{
\section{Discussion}

\paragraph{Relation to the unicycle, the bicycle and the ship in polar coordinates}
The kinematics \eqref{eq:kin} are those of the unicycle in polar coordinates \cite{uni} when $v_b=0$, and those of the surface vessel of \cite{ship}, where $v_b$ is the sway speed. The three models differ in the equation for $v_b$.

The kinematic bicycle of \cite{bike} is the grip limit of the model of Section \ref{sec:full}. A stiff, gripping rear tire gives $\alpha_r=0$ in \eqref{eq:slip}, which is $v_b=0$: the rear-axle midpoint $P$ moves along the heading. Assumption \ref{as:front} with $v_b=0$ is then $r_b=(u_b/L)\tan\varphi$, the steering relation of the bicycle.

The surface vessel of \cite{ship} has the sway equation $\dot v_b=X(u_b)\,r_b+Y_0\,v_b$ with $X(u_b)=X_0+X_1u_b$, a surge force and a yaw moment as inputs, and no input in sway. The drift model \eqref{eq:drift-model} has this structure. Its reference point $P$ is chosen as the body-frame origin of the vessel is chosen, as the point that the steering actuator does not accelerate sideways. Its sway equation \eqref{eq:d-v} has $X(u_b)=-u_b$, and its inputs $\tau_u$, $\tau_r$ are a longitudinal force and a yaw moment. The difference is in the sway damping. The vessel has the damping $Y_0v_b$, proportional to the sway speed. The drifting car has the friction $\sigma(\tau_u)$, which does not depend on the sway speed and which the forward input sets. The same friction term enters the yaw equation \eqref{eq:d-r}. The zero-sideslip point, which turns the vessel into a unicycle in \cite{ship}, is constructed from the damping $Y_0v_b$, and the drift model has no such term.

The tasks differ as well. Parking in \cite{uni,bike,ship} drives $\rho$ to zero, where the polar model is singular. The donut holds $\rho=R>0$ at the speed $V>0$, so the donut is an equilibrium at which the model is smooth, and the linearization \eqref{eq:lin} applies. The drift condition \eqref{eq:drift} excludes rest, so parking is outside the drift model.

\paragraph{Open-loop instability}
Voser, Hindiyeh and Gerdes \cite{vhg} hold the steering angle and the longitudinal velocity fixed. Their drift equilibria are then saddle points, with an unstable eigenvalue of $2.4$~s$^{-1}$ in their example, and their transfer function from the steering angle to the sideslip angle has a zero in the right half-plane. In the drift model the inputs held fixed are the longitudinal force and the yaw moment of the front tire force. Under Assumption \ref{as:front} this yaw moment does not respond to the motion of the car, and the instability of \cite{vhg} is absent. The instability of Proposition \ref{prop:eig} is a different one: it occurs only in the range \eqref{eq:unstable-range}, and its growth rate on the donut with $R=7$~m and $\beta=15^\circ$ is $0.04$~s$^{-1}$.
}

\appendices

\section{Expressions of the control law \eqref{eq:bs-law}}\label{app:impl}

{\renewcommand{\arraystretch}{1.25}
\par\smallskip\noindent{\footnotesize\begin{tabular}{@{}r@{\ }p{0.36\columnwidth}p{0.20\columnwidth}p{0.30\columnwidth}@{}}
\hline
 & Group & Expressions & Equations\\
\hline
 & Constants & $L$, $\tau_{\max}$, $V$, $\omega$ & $L=\ell_f+\ell_r$, \eqref{eq:sigma}, \eqref{eq:Vomega}\\
1 & Errors of the states & $\tilde\rho$, $\tilde\gamma$, $\tilde v$, $\tilde u$, $\tilde r$ & \eqref{eq:err-rho}--\eqref{eq:err-r}\\
2 & Velocity errors along the tangent and toward $O_d$, and virtual input of $\tilde\gamma$ & $e_t$, $e_n$, $\varpi$ & \eqref{eq:T-et}, \eqref{eq:T-en}, \eqref{eq:T-w}\\
3 & Position errors & $\varepsilon_\rho$, $\varepsilon_\gamma$ & \eqref{eq:eps-rho}, \eqref{eq:eps-gamma}\\
4 & Speeds of $P$ toward $O_d$ and along the tangent, tangent of the steering angle & $\nu$, $s$, $\kappa$ & \eqref{eq:nu}, \eqref{eq:s}, \eqref{eq:kap}\\
5 & Right sides of the model without the inputs & $\phi_\rho$, $\phi_\gamma$, $\phi_n$, $\phi_\varpi$ & \eqref{eq:bs-rho}, \eqref{eq:bs-gamma}, \eqref{eq:phi-n}, \eqref{eq:phi-w}\\
6 & Backstepping errors & $z_n$, $z_\varpi$ & \eqref{eq:zn}, \eqref{eq:zw}\\
7 & Values required of the two input terms & $a_n$, $a_\varpi$ & \eqref{eq:an}, \eqref{eq:aw}\\
8 & Coefficients of the two equations for the inputs & $D$, $A$, $B$, $C$ & \eqref{eq:lawD}, \eqref{eq:lawA}, \eqref{eq:lawB}, \eqref{eq:lawC}\\
9 & Angle of the force of the rear tires & $\theta$ & \eqref{eq:theta}\\
10 & Inputs & $\tau_u$, $\tau_r$ & \eqref{eq:law-u}, \eqref{eq:law-r}\\
11 & Drive force and front tire force & $F_x$, $F_f$ & \eqref{eq:forces}\\
\hline
\end{tabular}}\par\smallskip}

\section{Proofs of Proposition \ref{prop:donut} and Theorem \ref{prop:bs}}\label{app:proof}

\begin{proof}[Proof of Proposition \ref{prop:donut}]
At an equilibrium, \eqref{eq:d-v} gives $\sigma=u_b r_b$ and \eqref{eq:d-r} gives $\tau_r=u_b r_b/L$. Substituting $\tau_r$ in \eqref{eq:d-u} gives $\tau_u=-(\ell_f/L)\,v_b r_b$. With this $\tau_u$, \eqref{eq:sigma} and $\sigma=u_b r_b$ give $(u_b r_b)^2+(v_b r_b)^2=(\mu g)^2$. Equations \eqref{eq:d-rho}--\eqref{eq:d-gamma} with $\rho=R$ give $\tan\gamma=-u_b/v_b$ and $r_b=\sqrt{u_b^2+v_b^2}/R$. Writing $u_b=V\cos\beta$, $v_b=-V\sin\beta$ gives $V^2/R=\mu g$ and \eqref{eq:eq-state}--\eqref{eq:Vomega}. On the equilibrium, $\sqrt{(\mu N_r)^2-F_x^2}=\mu N_r\cos\beta$, which turns \eqref{eq:drift} into $\sin\beta/\cos^2\beta\ge3\mu N_r/C_r$. The left side equals $\tan\beta\sqrt{1+\tan^2\beta}$ and increases with $\beta$, and solving for $\tan\beta$ gives \eqref{eq:beta-drift}. By \eqref{eq:inputs} and \eqref{eq:loads}, $F_f=\mu N_f\cos\beta/\cos\varphi$, so $|F_f|\le\mu N_f$ is $|\tan\varphi|\le\tan\beta$, which by \eqref{eq:tanphi} is \eqref{eq:beta-front}.
\end{proof}

\begin{proof}[Proof of Theorem \ref{prop:bs}]
\emph{Target system and Lyapunov functions.} The proof shows that the closed-loop system in the states $(\varepsilon_\rho,\varepsilon_\gamma,z_n,z_\varpi,\zeta)$ is, for $|\tilde\gamma|<\pi/2$, the target system \eqref{eq:vec-cl} in components, with the equation of $\zeta$,
\begin{subequations}\label{eq:cl}
\begin{align}
\dot\varepsilon_\rho&=-k_\rho\,\varepsilon_\rho+\Omega\,\varepsilon_\gamma-\frac{k_\gamma}{R}\,\varepsilon_\gamma^2-z_n-\frac{\varepsilon_\gamma}{R}\,z_\varpi, \label{eq:cl-rho}\\
\dot\varepsilon_\gamma&=-\Omega\,\varepsilon_\rho-k_\gamma\,\frac{\sqrt{R^2-\varepsilon_\gamma^2}}{R}\;\varepsilon_\gamma-\frac{\sqrt{R^2-\varepsilon_\gamma^2}}{R}\;z_\varpi, \label{eq:cl-gamma}\\
\dot z_n&=-c_n z_n+\omega^2\varepsilon_\rho, \label{eq:cl-zn}\\
\dot z_\varpi&=-c_\varpi z_\varpi+\omega^2\,\frac{\rho}{R}\,\varepsilon_\gamma, \label{eq:cl-zw}\\
\textcolor{dkgreen}{\dot\zeta}&\textcolor{dkgreen}{{}=\lambda_0\,\zeta-\lambda_0N_1\big(z_n+k_\rho\,\varepsilon_\rho\big)} \notag\\
&\quad\textcolor{dkgreen}{{}+h_\varpi\big(z_\varpi+k_\gamma\,\varepsilon_\gamma\big)+\Delta_\zeta,} \label{eq:cl-z}
\end{align}
\end{subequations}
with $\Omega$ and $\rho>0$ of \eqref{eq:Omega-rho}, $\lambda_0$, $h_\varpi$ of \eqref{eq:lam0}, and $\Delta_\zeta$ of \eqref{eq:Delta} at the input errors given by the control law \eqref{eq:bs-law}, which is of second order in $(\varepsilon_\rho,\varepsilon_\gamma,z_n,z_\varpi,\zeta)$ at the origin by \eqref{eq:Delta-zero}, because these input errors are zero at the origin and continuously differentiable there, that the function
\begin{equation}\label{eq:W}
W=\frac12\Big(\frac{\varepsilon_\rho^2+\varepsilon_\gamma^2}{R^2}+\frac{z_n^2+z_\varpi^2}{V^2}\Big)
\end{equation}
satisfies
\begin{equation}\label{eq:Wdot}
\dot W=-k_\rho\,\frac{\varepsilon_\rho^2}{R^2}-k_\gamma\frac{\rho}{R}\,\frac{\varepsilon_\gamma^2}{R^2}-c_n\,\frac{z_n^2}{V^2}-c_\varpi\,\frac{z_\varpi^2}{V^2},
\end{equation}
and that the function
\begin{equation}\label{eq:Wz}
W_\zeta=W+\frac{q}{2}\,\frac{\zeta^2}{V^2}
\end{equation}
with
\begin{equation}\label{eq:q}
q=\frac{|\lambda_0|}{4}\,\min\bigg\{\frac{\omega^2}{\lambda_0^2N_1^2\,k_\rho},\ \frac{\omega^2}{2h_\varpi^2\,k_\gamma},\ \frac{c_n}{\lambda_0^2N_1^2},\ \frac{c_\varpi}{h_\varpi^2}\bigg\},
\end{equation}
without the two entries that contain $h_\varpi$ when $h_\varpi=0$, satisfies, wherever $\rho\ge R/2$,
\begin{equation}\label{eq:Wzdot}
\begin{aligned}
\dot W_\zeta\le{}&-\frac12\Big(k_\rho\,\frac{\varepsilon_\rho^2}{R^2}+\frac{k_\gamma}{2}\,\frac{\varepsilon_\gamma^2}{R^2}+c_n\,\frac{z_n^2}{V^2}+c_\varpi\,\frac{z_\varpi^2}{V^2}\Big)\\
&-\frac{q\,|\lambda_0|}{2}\,\frac{\zeta^2}{V^2}+q\,\frac{\zeta\,\Delta_\zeta}{V^2}.
\end{aligned}
\end{equation}

\emph{Virtual inputs for the position errors.} By \eqref{eq:eps}, $\dot\varepsilon_\rho=\phi_\rho+\varepsilon_\gamma\,\phi_\gamma$ and $\dot\varepsilon_\gamma=R\cos\tilde\gamma\;\phi_\gamma$. With $\phi_\rho$, $\phi_\gamma$ of \eqref{eq:bs-rho}, \eqref{eq:bs-gamma},
\begin{subequations}\label{eq:pf-eps}
\begin{align}
\dot\varepsilon_\rho&=\underbrace{(V-R\,\omega)}_{=\,0}\sin\tilde\gamma+R\,\frac{V\cos\tilde\gamma}{\rho}\,\sin\tilde\gamma \notag\\
&\quad-e_n-\sin\tilde\gamma\;\varpi, \label{eq:pf-eps-rho}\\
\dot\varepsilon_\gamma&=-\frac{V\cos\tilde\gamma}{\rho}\,\underbrace{\big(\rho-R\cos\tilde\gamma\big)}_{=\,\varepsilon_\rho}-\cos\tilde\gamma\;\varpi, \label{eq:pf-eps-gamma}
\end{align}
\end{subequations}
which is \eqref{eq:epsd-rho}, \eqref{eq:epsd-gamma}, since $R\sin\tilde\gamma=\varepsilon_\gamma$, $R\cos\tilde\gamma=\sqrt{R^2-\varepsilon_\gamma^2}$ and $V\cos\tilde\gamma/\rho=\Omega$. For the function $U$ of \eqref{eq:U}, the derivative along \eqref{eq:epsd-rho}, \eqref{eq:epsd-gamma} is
\begin{align}
\dot U&=\underbrace{\frac{\varepsilon_\rho\,\Omega\,\varepsilon_\gamma-\varepsilon_\gamma\,\Omega\,\varepsilon_\rho}{R^2}}_{=\,0}\;-\;\frac{\varepsilon_\rho}{R^2}\,e_n \notag\\
&\quad-\;\underbrace{\Big(\varepsilon_\rho+\sqrt{R^2-\varepsilon_\gamma^2}\Big)}_{=\,\rho}\frac{\varepsilon_\gamma\,\varpi}{R^3} \notag\\
&=-\frac{\varepsilon_\rho}{R^2}\,e_n-\frac{\rho}{R}\,\frac{\varepsilon_\gamma}{R^2}\,\varpi. \label{eq:Udot}
\end{align}
The two terms with $\Omega$ cancel, because they rotate $(\varepsilon_\rho,\varepsilon_\gamma)$. The virtual input $e_n$ enters $\dot U$ multiplied by $-\varepsilon_\rho/R^2$, and the virtual input $\varpi$ enters $\dot U$ multiplied by $-(\rho/R)\,\varepsilon_\gamma/R^2$ with $\rho>0$, although $\varpi$ enters both \eqref{eq:epsd-rho} and \eqref{eq:epsd-gamma}. This is the reason for the choice $e_n=k_\rho\,\varepsilon_\rho$ and $\varpi=k_\gamma\,\varepsilon_\gamma$: each virtual input makes its own term of \eqref{eq:Udot} negative. With the backstepping errors \eqref{eq:zn}, \eqref{eq:zw}, that is, with $e_n=k_\rho\varepsilon_\rho+z_n$ and $\varpi=k_\gamma\,\varepsilon_\gamma+z_\varpi$, \eqref{eq:epsd-rho}, \eqref{eq:epsd-gamma} become \eqref{eq:cl-rho}, \eqref{eq:cl-gamma}, and \eqref{eq:Udot} becomes
\begin{equation}\label{eq:Udot-z}
\dot U=-k_\rho\,\frac{\varepsilon_\rho^2}{R^2}-k_\gamma\,\frac{\rho}{R}\,\frac{\varepsilon_\gamma^2}{R^2}-\frac{\varepsilon_\rho}{R^2}\,z_n-\frac{\rho}{R}\,\frac{\varepsilon_\gamma}{R^2}\,z_\varpi.
\end{equation}

\emph{Step of backstepping: throttle and steering.} The last two terms of \eqref{eq:Udot-z} are the ones that the equations for $z_n$ and $z_\varpi$ have to cancel. With $W$ of \eqref{eq:W},
\begin{equation}\label{eq:pf-W}
\dot W=\dot U+\frac{z_n}{V^2}\,\dot z_n+\frac{z_\varpi}{V^2}\,\dot z_\varpi,
\end{equation}
and the choice \eqref{eq:cl-zn}, \eqref{eq:cl-zw} for $\dot z_n$, $\dot z_\varpi$ gives, with $\omega^2/V^2=1/R^2$,
\begin{subequations}\label{eq:pf-cancel}
\begin{align}
-\frac{\varepsilon_\rho}{R^2}\,z_n+\frac{z_n}{V^2}\big(-c_nz_n+\omega^2\varepsilon_\rho\big)&=-c_n\,\frac{z_n^2}{V^2}, \label{eq:pf-cancel-n}\\
-\frac{\rho}{R}\,\frac{\varepsilon_\gamma}{R^2}\,z_\varpi+\frac{z_\varpi}{V^2}\Big(-c_\varpi z_\varpi+\omega^2\,\frac{\rho}{R}\,\varepsilon_\gamma\Big)&=-c_\varpi\,\frac{z_\varpi^2}{V^2}, \label{eq:pf-cancel-w}
\end{align}
\end{subequations}
which with \eqref{eq:Udot-z} is \eqref{eq:Wdot}. The term $\omega^2\varepsilon_\rho$ in \eqref{eq:cl-zn} and the term $\omega^2(\rho/R)\,\varepsilon_\gamma$ in \eqref{eq:cl-zw} are there for these two cancellations, and they are the corresponding terms of $a_n$ and $a_\varpi$ in \eqref{eq:an}, \eqref{eq:aw}.

It remains to obtain \eqref{eq:cl-zn}, \eqref{eq:cl-zw} with the inputs. By \eqref{eq:epsd-en}, \eqref{eq:epsd-w} and the derivatives \eqref{eq:pf-eps} of $\varepsilon_\rho$, $\varepsilon_\gamma$, the equations \eqref{eq:cl-zn}, \eqref{eq:cl-zw} hold if and only if the input terms \eqref{eq:an-def} and \eqref{eq:aw-def} equal $a_n$ and $a_\varpi$ of \eqref{eq:an}, \eqref{eq:aw},
\begin{subequations}\label{eq:two-eqs}
\begin{align}
\big(\tau_u-\ell_r\kappa\,\tau_r\big)\cos\gamma+\sigma(\tau_u)\sin\gamma&=a_n, \label{eq:two-n}\\
\tau_r-\frac{\sigma(\tau_u)}{L}-\frac{\big(\tau_u-\ell_r\kappa\,\tau_r\big)\sin\gamma-\sigma(\tau_u)\cos\gamma}{\rho}&=\frac{a_\varpi}{R}. \label{eq:two-w}
\end{align}
\end{subequations}
These are two equations for the two inputs $\tau_u$, $\tau_r$. They are linear in the three quantities $\tau_u$, $\sigma(\tau_u)$, $\tau_r$, and by \eqref{eq:sigma} the first two of these are tied by the friction circle of the rear tires,
\begin{equation}\label{eq:circle}
\Big(\frac{\tau_u}{\tau_{\max}}\Big)^2+\Big(\frac{\sigma(\tau_u)}{\mu g}\Big)^2=1 .
\end{equation}
Solving \eqref{eq:two-w}, which is linear in $\tau_r$, for $\tau_r$ gives \eqref{eq:law-r}, with $D$ of \eqref{eq:lawD}. Substituting $\tau_r$ in \eqref{eq:two-n} gives one equation, linear in $\tau_u$ and $\sigma(\tau_u)$,
\begin{equation}\label{eq:one-eq}
\tau_u\cos\gamma+\sigma(\tau_u)\,\frac{B}{\mu g}=C,
\end{equation}
with $B$, $C$ of \eqref{eq:lawB}, \eqref{eq:lawC}. On the friction circle \eqref{eq:circle}, with the angle $\theta\in(-\pi/2,\pi/2)$ for which $\tau_u=\tau_{\max}\sin\theta$ and $\sigma=\mu g\cos\theta$, the equation \eqref{eq:one-eq} is
\begin{equation}\label{eq:trig}
A\sin\theta+B\cos\theta=C,
\end{equation}
which \eqref{eq:theta} solves. On the donut $\theta=\beta$, and the derivative of the left side of \eqref{eq:trig} with respect to $\theta$ is $-\mu g\,\ell_rR_f^2\sin\beta/(R^2L\cos\beta)\neq0$, so the control law is continuously differentiable in a neighborhood of the donut and equals \eqref{eq:eq-input} on it. With the two input terms \eqref{eq:an-def}, \eqref{eq:aw-def} equal to $a_n$ and $a_\varpi$, the input terms of \eqref{eq:epsd-z} are $N_1a_n+(\ell_r\kappa^*/R)\,a_\varpi$ plus the term with the square bracket in \eqref{eq:Delta}, which gives \eqref{eq:cl-z}.

\emph{Lyapunov function for all five states.} The function $W$ does not contain $\zeta$, and $\zeta$ is driven in \eqref{eq:cl-z} by the other four states. By \eqref{eq:cl-z},
\begin{equation}\label{eq:pf-z2}
\begin{aligned}
\frac{d}{dt}\,\frac{\zeta^2}{2V^2}={}&-|\lambda_0|\,\frac{\zeta^2}{V^2}+\frac{\zeta}{V}\Big[|\lambda_0|N_1\Big(\frac{z_n}{V}+\frac{k_\rho}{\omega}\,\frac{\varepsilon_\rho}{R}\Big)\\
&+h_\varpi\Big(\frac{z_\varpi}{V}+\frac{k_\gamma}{\omega}\,\frac{\varepsilon_\gamma}{R}\Big)\Big]+\frac{\zeta\,\Delta_\zeta}{V^2},
\end{aligned}
\end{equation}
in which $R/V=1/\omega$ is used. Each of the four products of $\zeta/V$ with another state is bounded by Young's inequality, with the weight $|\lambda_0|/8$ on $\zeta^2/V^2$. The four bounds use half of the damping $-|\lambda_0|\zeta^2/V^2$:
\begin{equation}\label{eq:pf-young}
\begin{aligned}
\frac{d}{dt}\,\frac{\zeta^2}{2V^2}\le{}&-\frac{|\lambda_0|}{2}\,\frac{\zeta^2}{V^2}+\frac{2}{|\lambda_0|}\Big[\frac{\lambda_0^2N_1^2k_\rho^2}{\omega^2}\,\frac{\varepsilon_\rho^2}{R^2}+\frac{h_\varpi^2k_\gamma^2}{\omega^2}\,\frac{\varepsilon_\gamma^2}{R^2}\\
&+\lambda_0^2N_1^2\,\frac{z_n^2}{V^2}+h_\varpi^2\,\frac{z_\varpi^2}{V^2}\Big]\\
&+\frac{\zeta\,\Delta_\zeta}{V^2}.
\end{aligned}
\end{equation}
Where $\rho\ge R/2$, the second term of \eqref{eq:Wdot} is at most $-(k_\gamma/2)\,\varepsilon_\gamma^2/R^2$. With $q$ of \eqref{eq:q}, each of the four terms in the square bracket of \eqref{eq:pf-young}, multiplied by $2q/|\lambda_0|$, is at most half of the corresponding term of $-\dot W$. The sum of \eqref{eq:Wdot} and $q$ times \eqref{eq:pf-young} is therefore \eqref{eq:Wzdot}. The damping of $W$ dominates the forcing of $\zeta$ by the other four states, and the damping $\lambda_0$ of $\zeta$ is kept at half its strength.

\emph{Region and rate.} Let $X=(\varepsilon_\rho/R,\allowbreak\ \varepsilon_\gamma/R,\allowbreak\ z_n/V,\allowbreak\ z_\varpi/V,\allowbreak\ \zeta/V)$, so that $W_\zeta$ lies between $\tfrac12\min\{1,q\}\,|X|^2$ and $\tfrac12\max\{1,q\}\,|X|^2$. For $|X|\le1/3$, \eqref{eq:rho-eps} gives $\rho/R\ge\sqrt{1-1/9}-1/3>1/2$. With strict inequality in \eqref{eq:beta-drift}, the error model and the control law are smooth in a neighborhood of the donut. By \eqref{eq:Delta-zero}, $\Delta_\zeta$ in \eqref{eq:cl-z} is of second order at the origin, so there exist $r_0\in(0,1/3]$ and $M>0$ such that $|\Delta_\zeta|\le M\,V\,|X|^2$ for $|X|\le r_0$. Then \eqref{eq:Wzdot} gives
\begin{equation}\label{eq:pf-cubic}
\begin{aligned}
\dot W_\zeta&\le-c_0\,|X|^2+q\,M\,|X|^3,\\
c_0&=\min\Big\{\frac{k_\rho}{2},\ \frac{k_\gamma}{4},\ \frac{c_n}{2},\ \frac{c_\varpi}{2},\ \frac{q\,|\lambda_0|}{2}\Big\},
\end{aligned}
\end{equation}
and $\dot W_\zeta\le-\tfrac12c_0|X|^2$ for $|X|\le r$, where $r=\min\{r_0,\allowbreak\ c_0/(2qM)\}$. The set $W_\zeta\le\tfrac12\min\{1,q\}\,r^2$ lies in $|X|\le r$ and is invariant, and in it
\begin{equation}\label{eq:pf-exp}
\begin{aligned}
\dot W_\zeta&\le-\frac{c_0}{\max\{1,q\}}\,W_\zeta,\\
|X(t)|&\le\sqrt{\frac{\max\{1,q\}}{\min\{1,q\}}}\;|X(0)|\;e^{-\frac{c_0}{2\max\{1,q\}}\,t}.
\end{aligned}
\end{equation}
The map from the errors $(\tilde\rho,\tilde\gamma,\tilde v,\tilde u,\tilde r)$ to $X$, composed of \eqref{eq:eps}, \eqref{eq:T}, \eqref{eq:T-z}, \eqref{eq:zn}, \eqref{eq:zw}, is smooth near the origin with the smooth inverse \eqref{eq:Tinv}, \eqref{eq:Ti-et}, \eqref{eq:eps-inv}, so \eqref{eq:pf-exp} gives the local exponential stability of the origin of \eqref{eq:err-model}. The equations \eqref{eq:cl-rho}--\eqref{eq:cl-zw} do not depend on $\zeta$, so the linearization of \eqref{eq:cl} is block triangular, with the eigenvalue $\lambda_0$ of \eqref{eq:cl-z}.
\end{proof}

The control law \eqref{eq:bs-law} is the solution of the two equations \eqref{eq:two-eqs} for the two inputs, with no approximation, and this is why the target system \eqref{eq:cl} has no terms left from the inputs. The throttle enters \eqref{eq:an-def}, \eqref{eq:aw-def} twice and nonlinearly, but the two equations have a closed-form solution for two reasons. They are linear in the steering input $\tau_r$, which is eliminated. What remains is one equation \eqref{eq:one-eq}, linear in the longitudinal force $\tau_u$ and the lateral friction $\sigma(\tau_u)$ of the rear tires, and these two lie on the friction circle \eqref{eq:circle}, on which a linear equation is solved by an angle. That angle is $\theta$ in \eqref{eq:theta}, the angle of the force of the rear tires from the lateral direction of the car, equal to $\beta$ on the donut. The quantities $a_n$ and $a_\varpi$ in \eqref{eq:an}, \eqref{eq:aw} are the values that the two input terms have to take: each cancels $\phi_n$ or $\phi_\varpi$ and supplies the terms of \eqref{eq:cl-zn} or \eqref{eq:cl-zw}. The control law is defined on the branch of \eqref{eq:trig} with $B>0$ and $A<C\le\sqrt{A^2+B^2}$, on which $\cos\theta>0$; the bound $C\le\sqrt{A^2+B^2}$ is the friction limit of the rear tires.

The identity \eqref{eq:Wdot} holds wherever the control law is defined. Its right side is negative definite in $(\varepsilon_\rho,\varepsilon_\gamma,z_n,z_\varpi)$, because $\rho>0$, so $W$ is a strict Lyapunov function for these four states and not only near the donut. The virtual inputs add damping and cancel nothing: the rotation of $(\varepsilon_\rho,\varepsilon_\gamma)$ at the rate $\Omega$ is kept in \eqref{eq:cl-rho}, \eqref{eq:cl-gamma}, and $k_\rho$, $k_\gamma$ set its decay. The equation \eqref{eq:cl-z}, in green, is the one studied separately from the other four. The four equations \eqref{eq:cl-rho}--\eqref{eq:cl-zw} form a system of their own, with the Lyapunov function $W$, and their states drive \eqref{eq:cl-z}, which has the decay rate $-\lambda_0$ and the perturbation $\Delta_\zeta$ of second order. With the other four states at zero, $\zeta$ is proportional to the speed error of a car that is on the donut circle with the sideslip angle of the donut.

\section{Linearization: five states, two inputs}\label{app:lin}

\begin{proposition}[Open-loop eigenvalues]\label{prop:eig}
The eigenvalues of $A$ in \eqref{eq:A} are
\begin{equation}\label{eq:eigs}
\begin{aligned}
\lambda_1&=0,\qquad
\lambda_{2,3}=\pm j\,\omega,\\
\lambda_{4,5}&=\frac{\omega}{2}\left[\frac{\ell_r}{L}\,\kappa^*\pm\sqrt{\Big(\frac{\ell_r}{L}\,\kappa^*\Big)^{2}-\frac{4\ell_f}{L}}\;\right],
\end{aligned}
\end{equation}
where $\lambda_1$ is the eigenvalue of the yaw-rate error, $\lambda_{2,3}$ are those of the position errors, and $\lambda_{4,5}$ are those of the speed errors. The pair $\lambda_{4,5}$ has negative real parts when $\sin\beta>L/R$ and positive real parts when $\sin\beta<L/R$.
\end{proposition}

\begin{proof}
The matrix $A$ is block upper triangular. Its diagonal blocks have the characteristic polynomials $s^2+\omega^2$, $s^2-(\ell_r/L)\,\omega\kappa^*s+(\ell_f/L)\,\omega^2$ and $s$, and the sign of the real parts of $\lambda_{4,5}$ is the sign of $\kappa^*$ in \eqref{eq:kappa}.
\end{proof}

The position errors are marginally stable: with the speed and yaw-rate errors at zero, $P$ moves on a circle of radius $R$ whose center is displaced from $O_d$, and $\tilde\rho$, $\tilde\gamma$ oscillate once per lap. The speed errors are unstable for a donut with small sideslip relative to its tightness, $\sin\beta<L/R$, which by \eqref{eq:beta-front} is the range
\begin{equation}\label{eq:unstable-range}
\frac{L}{2R}\le\sin\beta<\frac{L}{R},
\end{equation}
in which the front wheels are turned into the turn, $\kappa^*>0$, and the component of the front tire force along the car acts on the speed errors as negative damping.

\begin{proposition}[Controllability]\label{prop:ctrb}
For \eqref{eq:A}, the pair $(A,B)$ is controllable if
\begin{equation}\label{eq:ctrb-cond}
\begin{aligned}
&R^2\big[4\ell_f^2+\ell_r(2\ell_f-\ell_r)\sin^2\beta\big]-\ell_r^2L^2\sin^2\beta\\
&\quad+2RL\,\ell_r\sin\beta\,\big(\ell_f+\ell_r\sin^2\beta\big)\neq0,
\end{aligned}
\end{equation}
and in particular for every donut with $R\ge L$ of a car with $\ell_r\le2\ell_f$.
\end{proposition}

\begin{proof}
By direct computation, the determinant of the $5\times5$ matrix formed by $B$, $AB$, and the first column of $A^2B$ is the left side of \eqref{eq:ctrb-cond} multiplied by $-\omega^2/(R^2\ell_f^2\cos^3\beta)$. For $\ell_r\le2\ell_f$ the first term on the left side of \eqref{eq:ctrb-cond} is at least $4R^2\ell_f^2$. For $R\ge L$ and $\ell_r\le2\ell_f$ the third term is at least $2L^2\ell_r\ell_f\sin\beta\ge L^2\ell_r^2\sin^2\beta$, which is the second term. The left side of \eqref{eq:ctrb-cond} is then positive.
\end{proof}

\begin{proof}[Proof of Proposition \ref{prop:lqr}]
By Proposition \ref{prop:ctrb} the pair $(A,B)$ is controllable, and so is $(\bar A,\bar B)$. The Riccati equation \eqref{eq:riccati} then has a unique symmetric positive definite solution $P$, and $\bar A-\bar B\bar B^\top P$ is Hurwitz. With $K=S_w\bar B^\top PS_x^{-1}$, \eqref{eq:AbBb} gives $A-BK=\omega\,S_x(\bar A-\bar B\bar B^\top P)S_x^{-1}$, which is Hurwitz. It is the Jacobian of the closed-loop system at the origin, where the right side of \eqref{eq:err-model} is continuously differentiable by the strict inequality in \eqref{eq:beta-drift}.
\end{proof}

\section*{Acknowledgment}
The author thanks Velimir Todorovski for very valuable feedback, as well as Kristin Pettersen for introducing him to stabilization under sideways drifting in control of ships. The author's problems, ideas, and results were developed with the assistance of Claude and ChatGPT in final theorem formulation, proofs, and drafting throughout the paper, under the author's correction and complete verification.

\makeatletter\def\@IEEEBIOskipN{2.5\baselineskip}\makeatother
\vskip 0pt plus -1fil
\begin{IEEEbiography}[{\includegraphics[width=1in,height=1.25in,clip,keepaspectratio]{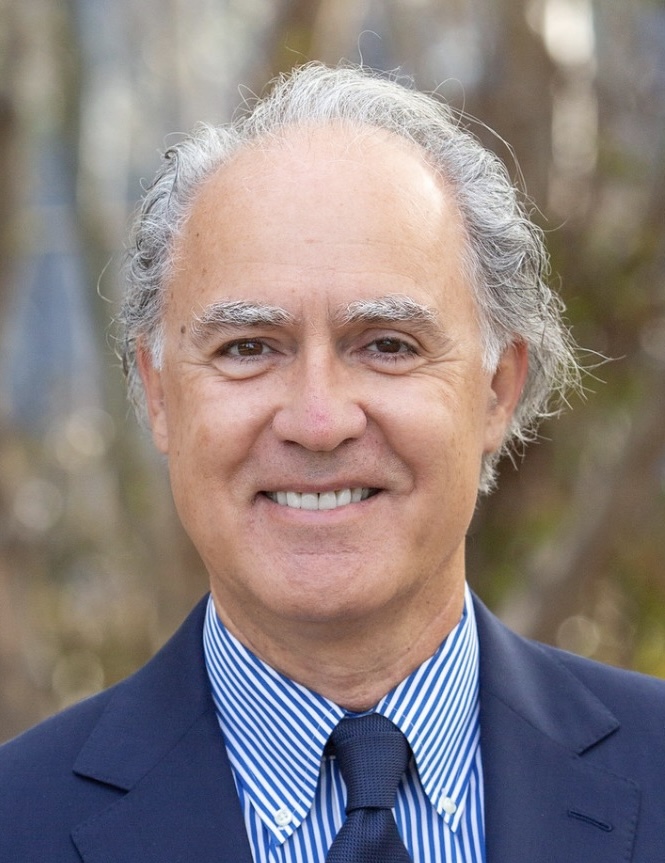}}]{Miroslav Krsti\'c}
(Fellow, IEEE) received his Ph.D. in electrical engineering from UC Santa Barbara, CA, USA in 1995. He has served as professor and senior associate vice chancellor for research at UC San Diego, CA, USA and is the current editor-in-chief of IEEE Transactions on Automatic Control. He is the recipient of the IEEE Brockett Award and Bode Lecture Prize, ASME Oldenburger Medal, SIAM Reid Prize, Bellman Award, and other recognitions, including the Chestnut and Axelby awards, as well as several IFAC TC awards. He is a member of Academia Europaea and the Serbian Academy of Sciences and Arts, and fellow of IEEE, IFAC, SIAM, ASME, AIAA, AAAS. He is Fellow-Ambassador to the French CNRS. Krstic was EiC of Systems \& Control Letters and senior editor in Automatica. He is a coauthor of 19 books and several hundred papers on various nonlinear, adaptive, and infinite-dimensional control subjects.
\end{IEEEbiography}

\end{document}